\documentclass[aps,pra,reprint,floatfix,nofootinbib]{revtex4-2}

\usepackage{graphicx}  
\usepackage{dcolumn}   
\usepackage{bm}        
\usepackage{mathtools}
\usepackage{cuted}
\usepackage{lineno}
\usepackage{xcolor}
\usepackage{amsfonts}
\usepackage{amsmath}
\usepackage{amssymb}

\usepackage{hyperref} 
\definecolor{darkblue}{rgb}{0, 0, 0.5}
\hypersetup{
    colorlinks=true,       
    linkcolor=darkblue,    
    citecolor=purple,      
    filecolor=magenta,     
    urlcolor=darkblue,     
}

\usepackage{setspace}
\newcommand*{\ii}{\mathrm{i}}      
\newcommand*{\dd}{\mathrm{d}}      
\newcommand*{\WF}{\mathcal{W}}     
\newcommand*{\J}{\mathcal{J}}     
\newcommand*{\E}{\mathcal{E}}  
\newcommand*{\F}{\mathcal{F}}  
\renewcommand*{\k}{\kappa }           
\renewcommand*{\H}{\mathcal{H}} 
\renewcommand*{\L}{\mathcal{L}}    
\newcommand*{\D}{\mathcal{D}}      
\newcommand*{\WE}{\mathbb{W}}      
\newcommand*{\R}{\mathbf{R}}       
\newcommand*{\K}{\mathbf{K}}       
\newcommand*{\A}{\mathbf{A}}
\newcommand*{\G}{\mathbf{H}}
\newcommand*{\B}{\mathbf{B}}
\newcommand*{\Q}{\mathcal{Q}}
\newcommand*{\C}{\mathcal{C}}      
\newcommand*{\q}{\mathbf{q}}       
\newcommand*{\LG}{\mathrm{LG}}     
\newcommand*{\BG}{\mathrm{BG}}     
\newcommand*{\GA}{\boldsymbol{\Gamma}} 

\makeatletter
\renewcommand\Dated@name{}
\makeatother

\begin{document}

\title{\textbf{Unified phase-space theory of Helmholtz–Gauss beams} }%

\author{Agust\'{i}n Dom\'{i}nguez-Cruz}
\author{Julio C. Guti\'{e}rrez-Vega}%
 \email{Contact author: juliocesar@tec.mx}
\affiliation{ Photonics and Mathematical Optics Group, Tecnol\'{o}gico de Monterrey, Monterrey 64849, M\'{e}xico}%

\date{}

\begin{abstract}
We present a general framework for the Wigner distribution function (WDF) of Helmholtz–Gauss (HzG) wave fields. The WDF is written as a rapidly convergent series of modified Bessel functions and is completely determined by the complex Fourier coefficients of the spectral function of the underlying nondiffracting Helmholtz beam. Using these same coefficients, we also obtain the normalization constant of any HzG wave as a rapidly convergent series, and show how symmetry constraints on the Fourier coefficients induce corresponding symmetry relations of the WDF in phase space. We prove that the HzG WDF has the universal structure of a four-dimensional Gaussian in phase space, multiplied by a modulation that, in general, depends on the Hamiltonian, orbital angular momentum, and two angles, all expressed in terms of phase-space variables. We apply this formalism to the four fundamental HzG families, presenting explicit expressions for the WDFs of the Mathieu–Gauss, parabolic–Gauss, and cosine- and sine–Gauss beams, and confirming previous results for Bessel–Gauss beams. The formalism can be readily applied to any superposition of HzG waves. Finally, we derive a secondary representation that yields an equivalent expansion in products of Laguerre–Gauss functions, connecting the general HzG beam to the eigenmodes of the paraxial wave equation.
\end{abstract}

\maketitle

\noindent\small
\copyright~2026 American Physical Society.
This is the accepted manuscript of the following article:
A. Dom\'{\i}nguez-Cruz and J. C. Guti\'errez-Vega,
``Unified phase-space theory of Helmholtz--Gauss beams,''
Phys. Rev. A, Vol.~113, No.~5, 053532, 2026.
The final published version is available from
\href{https://doi.org/10.1103/bpp7-gy6h}{https://doi.org/10.1103/bpp7-gy6h}.
This manuscript version is posted with permission for non-commercial scholarly use.
\normalsize

\section{Introduction}

Helmholtz–Gauss (HzG) beams constitute a physically realizable, finite-energy implementation of ideal nondiffracting waves \cite{P22}. While ideal nondiffracting solutions of the Helmholtz equation possess infinite transverse extent and therefore infinite energy \cite{Durnin1987,McGloin2005,Cespedes2021}, their Gaussian-apodized counterparts preserve their structural propagation invariance over extended distances while remaining experimentally feasible \cite{P32,nguyen2025}. Within this framework, four fundamental HzG families arise from separating variables of the two-dimensional (2D) Helmholtz equation in the only coordinate systems that admit complete orthogonal solutions: Bessel-Gauss (BG) beams in circular \cite{Gori1987,Cespedes2021}, Mathieu-Gauss (MG) beams in elliptic \cite{P02,Atefeh,Nadgaran2010,Volke}, parabolic-Gauss (PG) beams in parabolic \cite{P12,nadgaran2015}, and cosine–Gauss (CG) beams in Cartesian coordinates \cite{nadgaran2015,lin2012}. Because of their remarkable diffraction-resistant properties and rich mathematical structure, these beams have been extensively investigated both theoretically and experimentally, with applications ranging from optical manipulation and microscopy to beam shaping and the generation of structured light.

The Wigner distribution function (WDF) provides a powerful phase-space representation that simultaneously encodes spatial and momentum (or spectral) information of optical fields, offering a bridge between wave optics and geometrical optics \cite{alonso2011wigner,Scully,Lee,Case2008}. In optical science, the WDF has become a standard analytical tool for characterizing coherence, propagation through optical systems, and beam quality \cite{Bastiaans1979,BastiaansCHAPTER,BARTELT198032}. Closed-form WDF expressions are well known for several canonical beam families, including Hermite–Gauss \cite{Agarwal2002} and Laguerre–Gauss (LG) modes \cite{Gase,Agarwal2002,Calvo}, and more recently for Ince–Gauss beams \cite{P129,Dominguez-Cruz:26,Rosales}, whose elliptic symmetry introduces additional phase–space structure. The WDF of pure Helmholtz wavefields was also studied theoretically \cite{Wolf}. In contrast, within the broader HzG framework, progress has been partial until recently, when a closed analytical expression for the WDF of BG beams was derived, underscoring the need for a more comprehensive theoretical treatment that encompasses the remaining families.

Recent advances in structured-light engineering have demonstrated increasingly sophisticated control over the spatial degrees of freedom of optical fields, including the generation, transformation, and multiplexing of spatial modes for applications in optical communications and information processing \cite{wang2021}. In particular, high-dimensional encoding using spatial modes and controlled mode transformations has enabled scalable implementations in free-space optical systems and quantum communication protocols \cite{meyer2025}. In parallel, optical systems capable of transforming canonical beam families, such as Hermite–Gauss modes, have further highlighted the importance of understanding modal structure and propagation in a unified framework \cite{zhou2020}. These developments underscore the relevance of phase-space descriptions, such as the WDF, as a natural tool for analyzing and engineering structured optical fields.

In this work, we develop a unified theory for the WDF of HzG beams. Our formalism applies to arbitrary HzG wavefields and is not restricted to a particular coordinate system or symmetry class. In particular, using our general formalism, we obtain explicit analytical expressions for the WDFs of the Mathieu–Gauss, parabolic–Gauss, cosine–Gauss, and sine–Gauss beams, thereby completing the phase–space characterization of the four fundamental HzG families. A key element of our approach is the expansion of the angular spectrum in complex Fourier coefficients, which enables us to derive compact, rapidly convergent general expressions for the WDF in terms of modified Bessel series. During this development, we derived a general normalization scheme applicable to any HzG beam.

In addition, we show that the WDF of HzG beams can be expressed naturally and compactly in terms of a set of phase-space quantities: a set of quadratic phase-space forms, together with a simple complex phase-space function that enters linearly in phase-space variables. Under suitable conditions, the quadratic sector can be mapped onto a two-sphere associated with an underlying SU(1,1) structure, thereby revealing a clear geometric interpretation in which beam symmetries manifest as well-defined rotations and reflections in phase space. 

Beyond providing explicit formulas, the proposed framework reveals the intrinsic phase-space symmetry structure of HzG beams. The Fourier-coefficient formalism allows a systematic exploration of parity, conjugation, and rotational symmetries directly at the Wigner-function level, offering insight into invariance properties previously hidden in coordinate-space descriptions. Furthermore, we show that the general HzG WDF can be expressed as a weighted sum of LG functions, thereby establishing a connection between nondiffracting beam families and paraxial eigenmodes. The resulting theory, therefore, not only generalizes and unifies previously isolated results but also provides a versatile and conceptually transparent framework for analyzing structured optical fields in phase space, with potential impact on beam engineering, optical information processing, and coherence theory.

The structure of the paper is as follows: We begin by establishing the notation and basic definitions for HzG beams and their phase-space representation. We then derive a general expression for their WDF in terms of the Fourier coefficients of the angular spectrum of the underlying ideal nondiffracting beam, reducing the problem to a rapidly convergent series. This formulation also reveals the natural phase-space variables that control the structure of the WDF, including quadratic forms and phase-dependent contributions. We then show how any phase-space symmetry exhibited by HzG beams arises from symmetry relations satisfied by their Fourier coefficients. Subsequently, we apply the general theory to the four fundamental families of HzG beams, obtaining explicit analytical expressions and identifying their symmetry properties in phase space. We discuss the advantages of the Fourier-coefficient approach and its connection to Laguerre–Gauss modes, highlighting the broader implications of the formalism for the analysis and engineering of structured optical fields. Finally, we address the propagation of the WDF throughout paraxial ABCD systems and exemplify these results with a $2f$ system.

\section{Basic definitions and nomenclature}
We first establish the notation and definitions used in this work. 

\subsection{Helmholtz–Gauss beams and normalized coordinates}

The field at the plane $z=0$ of a monochromatic HzG beam $U(\mathbf{r},z)$ with wave number $k$ is given by \cite{P22}%
\begin{equation}
   U(\mathbf{r},0) \propto \exp(-r^2/w_0^2)~\Psi(\mathbf{r};k_t),
   \label{HzG0}
\end{equation}
where $\mathbf{r}=(x,y)^{\mathsf T}=(r\cos\theta,r\sin\theta)^{\mathsf T}$ is the transverse position vector, the superscript ${\mathsf T}$ means transpose operation, $w_0$ is the width parameter of the Gaussian apodization, and $\Psi(\mathbf{r};k_t)$ is the transverse field of the ideal nondiffracting beam $\Psi(\mathbf{r};k_t)\exp(ik_z z)$ propagating into positive $z$ direction. The transverse and longitudinal components of the wave vector $\mathbf{k}$ satisfy $k^2=k_t^2+k_z^2$. The field \eqref{HzG0} constitutes a physically realizable implementation of an ideal nondiffracting beam, and its propagation along the $z$ axis has been well characterized in several papers \cite{P22,P32,P36}.

For analyzing the WDF of HzG beams, it is more convenient to use dimensionless position and momentum coordinates. Taking $w_0/\sqrt{2}$ as the characteristic length of the problem, we define the dimensionless transverse position and momentum vectors as
\begin{align}
\R &= 
\begin{pmatrix} X\\ Y \end{pmatrix} \equiv \left(\frac{\sqrt{2}x}{w_0},\frac{\sqrt{2}y}{w_0}\right)^{\mathsf T} 
= \begin{pmatrix} R\cos\theta \\ R\sin\theta \end{pmatrix},
\label{Norm_pos}
\\[2pt]
\K &= 
\begin{pmatrix} U\\ V \end{pmatrix} \equiv \left(\frac{w_0 k_x}{\sqrt{2}},\frac{w_0 k_y}{\sqrt{2}}\right)^{\mathsf T} 
= \begin{pmatrix} K\cos\phi \\ K\sin\phi \end{pmatrix}.
\end{align}

A point in four-dimensional (4D) phase space is specified by the four-vector 
\begin{equation}
\GA=(\R,\K)^{\mathsf T}=(\GA_x,\GA_y)^{\mathsf T}, 
\end{equation}
where $\GA_x=(X,U)^{\mathsf T}$ and $\GA_y=(Y,V)^{\mathsf T}$ correspond to the two-dimensional phase-space planes along the $x$ and $y$ directions, respectively. 

In dimensionless coordinates, we write the normalized HzG beam \eqref{HzG0} as 
\begin{equation}\label{HzG_norm_wave}
    U(\R;\k)=N\sqrt{\frac{e^\sigma}{\pi}}e^{-R^2/2}~\Psi(\R;\k), \quad  
    \begin{array}
    [c]{l}%
    \k \equiv k_t w_0 / \sqrt{2},\\ [2pt]
    \sigma \equiv \kappa^2 / 2,
\end{array}
\end{equation}
where $\k$ is the dimensionless transverse wave number, $N$ is the normalization constant that ensures $\langle U| U \rangle =1$, and the square root factor was extracted from $N$ for future convenience.  

The transverse wavefield $\Psi(\R;\k)$ in \eqref{HzG_norm_wave} is a solution of the two-dimensional Helmholtz equation
\begin{equation}
\left(\nabla_{\R}^{2}+\k^{2}\right)\Psi(\R;\k)=0,
\label{Hz_Eq_norm}
\end{equation}
and can be expanded in terms of plane waves whose transverse wave vectors $\boldsymbol{\k}=\left(\k\cos\phi, \k\sin\phi\right)^{\mathsf T}$ lie on a circular ring of radius $\k$ in momentum space, namely
\begin{equation}
\Psi(\R;\k)
= \int_{-\pi}^{\pi}\frac{\dd \phi}{2\pi}\psi(\phi)e^{\ii \, \boldsymbol{\k} \cdot \R},
\label{PW_exp_norm}
\end{equation}
where $\psi(\phi)$ is the spectral function of $\Psi(\R;\k)$ that modulates the amplitude of the constituent plane waves. 

The angular spectrum $\psi(\phi)$ is a periodic function that, in turn, can be expanded using a complex Fourier series on $\phi\in(-\pi,\pi]$, namely
\begin{equation}
\psi(\phi)=\sum_{n\in\mathbb{Z}} \! c_{n}\mathrm{e}^{\ii n\phi}.
\label{Fourier_psi}
\end{equation}
Therefore, a nondiffracting field $\Psi(\R;\k)$, and thus its corresponding HzG beam, can be specified either by giving directly the function $\Psi(\R;\k)$ in $\R$ space, its spectral function $\psi(\phi)\delta(K-\k)$ in momentum space $\K$, or the set of Fourier coefficients $c_n$.

\medskip
The representation in momentum space $\K$ of the HzG beams can be obtained from \eqref{HzG_norm_wave} by evaluating its 2D Fourier transform $\widetilde{f}(\K) = \langle \K| f \rangle = (1/2\pi)\int_{\mathbb{R}^2} \dd^2 \R ~e^{-\ii \K\cdot\R}f(\R)$, we have
\begin{equation}
    \widetilde{U}(\K;\k)=N\sqrt{\frac{1}{\pi e^\sigma}}e^{-K^2/2}~\Psi\left(\frac{\K}{\ii};\k\right).
\label{HzG_FT}
\end{equation}
Whereas the HzG beam exhibits oscillatory behavior in position space $\R$, in momentum space $\K$, it is represented as an annular ring with mean radius $\k$. The thickness of this ring is controlled by the Gaussian apodization \cite{P22}: as the width $w_0$ (or $\k$) increases, the HzG beam approaches a nondiffracting beam, causing the ring to become thinner and increasingly resemble a circular delta function whose amplitude is modulated by the spectral function $\psi(\phi)$.

\subsection{Four fundamental families of HzG beams}

The spectral function $\psi(\phi)$ that defines the HzG beam is generally complex and arbitrary, allowing an infinite number of ways to shape the beam. However, four specific spectral functions are particularly relevant because they correspond to the only four complete families of solutions to the 2D Helmholtz equation \eqref{Hz_Eq_norm} obtained by the method of separation of variables. These families are Bessel beams in circular coordinates, Mathieu beams in elliptic coordinates, parabolic beams in parabolic coordinates, and cosine and sine beams in Cartesian coordinates. 

To provide a reference point, Table \ref{tab:ideal-families} presents the mathematical forms for each family. The notational details for each family will be explained later during the analysis of the WDF for each family. Nevertheless, for the upcoming sections, it is helpful to establish the relations for the Bessel and BG families here.

\begin{table*}[t]
\centering
\caption{Fundamental families of nondiffracting beams.}
\label{tab:ideal-families}
\renewcommand{\arraystretch}{1.25}
\setlength{\tabcolsep}{8pt}
\begin{tabular}{@{}l c c@{}}
\hline
Family & Even parity & Odd parity \\
\hline
Bessel &
$\Psi^{\mathrm{eB}}_{m}= J_m(\kappa R)\cos(m\theta)$
&
$\Psi^{\mathrm{oB}}_{m}= J_m(\kappa R)\sin(m\theta)$
\\[6pt]
Mathieu &
$\Psi^{\mathrm{eM}}_{m}= \mathrm{Mc}_{m}^{(1)}(\xi;\epsilon\sigma/2)\,\mathrm{ce}_{m}(\eta;\epsilon\sigma/2)$
&
$\Psi^{\mathrm{oM}}_{m}= \mathrm{Ms}_{m}^{(1)}(\xi;\epsilon\sigma/2)\,\mathrm{se}_{m}(\eta;\epsilon\sigma/2)$
\\[6pt]
Parabolic &
$\Psi^{\mathrm{eP}}_{a}
= \tfrac{|\Gamma_{1}|^{2}}{\pi\sqrt{2}}\,
\mathrm{Pe}(\sqrt{2\k} \chi;a)\,
\mathrm{Pe}(\sqrt{2\k} \tau;-a)$
&
$\Psi^{\mathrm{oP}}_{a}
= \tfrac{2|\Gamma_{3}|^{2}}{\pi\sqrt{2}}\,
\mathrm{Po}(\sqrt{2\k} \chi;a)\,
\mathrm{Po}(\sqrt{2\k} \tau;-a)$
\\[6pt]
Cartesian &
$\Psi^{\mathrm{C}}= \cos(\kappa Y)$
&
$\Psi^{\mathrm{S}}= \sin(\kappa Y)$
\\
\hline
\end{tabular}
\end{table*}

\subsubsection{Bessel-Gauss beams}

The transverse field of the $m$th order Bessel beam \cite{Durnin1987,McGloin2005,Cespedes2021}
\begin{equation}
    \Psi_m^{\mathrm{B}}(\R;\k)=J_{m}(\k  R)e^{\ii m\theta}, \qquad m=0,\pm1,\pm2,\dots,
\end{equation}
is the separable solution of Eq.~\eqref{Hz_Eq_norm} in polar coordinates $(X,Y)=(R\cos\theta,R\sin\theta)$ with $R\in[0,\infty)$, $\theta\in(-\pi,\pi]$, where $J_{m}$ denotes the Bessel function of the first kind. Its spectral function in Eq.~\eqref{PW_exp_norm} is given by
\begin{equation}
\psi_{m}^{\mathrm{B}}(\phi) = (-\ii)^{m}e^{\ii m\phi},
\label{Bessel_spectral_function}
\end{equation}
which implies that the expansion \eqref{Fourier_psi} has only one term, that is, 
\begin{equation}
    c_n^{\mathrm{B}} = (-\ii)^n \delta_{m,n}
    \label{cnB}
\end{equation}
where $\delta_{m,n}$ is the Kronecker delta.

The Gaussian–apodized counterpart of the Bessel beam is the BG beam that at $z=0$ takes the form \cite{P22,Gori1987}
\begin{equation}
\BG_{m}(\R;\k) = \sqrt{\frac{\mathrm{e}^{\sigma}}{\pi I_{m}(\sigma)}}\mathrm{e}^{-R^{2}/2}J_{m}(\k R)\mathrm{e}^{\ii m\theta},
\label{BG_def}
\end{equation}
where $I_{m}$ is the modified Bessel function of the first kind. The square root factor ensures that the BG beams are normalized such that they form an orthonormal family, i.e., $\langle \BG_m | \BG_{m'} \rangle = \delta_{m,m'}$.

\subsection{Quadratic phase-space forms}

A key role in our analysis is played by the quadratic phase-space forms
\begin{subequations}
\label{GG}%
\begin{alignat}{2}
\E & \equiv R^2\cos2\theta +K^2\cos2\phi =U^2+X^2-V^2-Y^2, \label{E}\\ 
\F & \equiv R^2\sin2\theta +K^2\sin2\phi = 2\left( UV+XY\right), \label{F} \\
\J & \equiv 2\R \times \K=2(XV-YU),  \label{Angular momentum} \\
\H & \equiv R^2+K^2= U^2+X^2+V^2+Y^2, \label{Hamiltonian}\\
\L &\equiv K^{2}-R^{2}=U^{2}+V^{2}-X^{2}-Y^{2}, \label{Lagrangian} \\
\D &\equiv 2\K \cdot \R = 2(UX+VY). \label{Dot product} 
\end{alignat}
\end{subequations}
In the context of the isotropic 2D harmonic oscillator \cite{P129,Dominguez-Cruz:26}, the physical meaning of the quadratic phase-space forms is 
\begin{itemize}
\item $\H$ is the Hamiltonian, i.e., horizontal energy $E_X$ plus vertical energy $E_Y$.
\item $\L$ is the Lagrangian.
\item $\D$ is the position momentum dot product.
\item $\J$ is the $z$ component of the orbital angular momentum.
\item $\E$ is the subtraction of the horizontal energy minus the vertical energy.
\item $\F$ is the energy difference between the $45^{\circ}$ axis and the $135^{\circ}$ axis.
\end{itemize}
The quantities $(\H,\J,\E,\F)$ are invariants of the harmonic oscillator. 

Using the Poisson bracket $[,]$ in dimensionless coordinates, the first three quantities, $\{\E,\F,\J\}$, form a basis for the $\mathfrak{su}(2)$ algebra \cite{Agarwal2002}:
\begin{subequations} \label{su(2)_gen}
\begin{align}
\lbrack\E/4,\F/4]  & =\J/4,\\
\lbrack\J/4,\E/4]  & =\F/4,\\
\lbrack\F/4,\J/4]  & =\E/4,
\end{align}
\end{subequations}
and satisfy the Poincaré-sphere relation $\H^2=\E^2+\F^2+\J^2$, where $\H$ is the radius of the sphere. The components of the three-vector 
\begin{equation}
    \G\equiv(\E,\F,\J)^{\mathsf T} 
\end{equation}
Poisson-commute with $\H$ and therefore represent constants of motion of the two-dimensional harmonic oscillator \cite{P129}. 

On the other hand, the last three quadratic forms $\{\H,\L,\D\}$ generate the $\mathfrak{su}(1,1)$ algebra \cite{10.1143/ptp/91.1.49}:
\begin{subequations}
\begin{align}
    [\H/4,\L/4] &=\D/4,\\ 
    [\D/4,\H/4] &=\L/4,\\
    [\L/4,\D/4] &= -\H/4,
\end{align}
\end{subequations}
and satisfy a sphere relation $\H^2=\J^2+\D^2+\L^2$ where in the context of $\mathfrak{su}(1,1)$, $\J^2$ corresponds to the Casimir. 

Since $\H$ is the only positive-definite quadratic form, we have the following relation relating the two triplets
\begin{equation}
    \H = \sqrt{\E^{2} + \F^{2} + \J^{2}} = \sqrt{\J^{2} + \L^{2} + \D^{2}}.
\label{sphere-relations}
\end{equation}
Thus, the six quadratic forms in Eqs.~\eqref{GG} include a compact $\mathfrak{su}(2)$ subalgebra spanned by $(\E,\F,\J)$ and a
noncompact $\mathfrak{su}(1,1)$ subalgebra spanned by $(\H,\L,\D)$. These subalgebras are linked by the two sphere relations in Eq.~\eqref{sphere-relations}, so the number of independent phase-space parameters is reduced from six to four.

\subsection{Wigner distribution function}
Given a square–integrable normalized transverse field $f(\R)$, its WDF in the dimensionless phase space $\GA$ is defined as \cite{alonso2011wigner}
\begin{equation}
\WF^{f}(\GA)=\int_{\mathbb{R}^2} \! \frac{\dd^{2}\q}{(2\pi)^{2}}e^{-\ii\K\cdot\q}f^{*}\!\left(\R-\frac{\q}{2}\right)f\!\left(\R+\frac{\q}{2}\right),
\label{WDF_def}
\end{equation}
where the integration extends over the entire transverse plane $\q=(q_x,q_y)^{\mathsf T}$. The WDF~\eqref{WDF_def} satisfies the marginal relations
\begin{subequations}\label{marginals}
    \begin{align}
    \int_{\mathbb{R}^2} \dd^{2}\K ~\WF^{f}(\GA) &= \left| f(\R) \right|^{2},\\
    \int_{\mathbb{R}^2} \dd^{2}\R ~\WF^{f}(\GA) &= \left| \widetilde{f}(\K) \right|^{2},\\
    \int_{\mathbb{R}^4} \dd^4 \GA ~\WF^{f}(\GA) &= 1,
\end{align}
\end{subequations}
where $\widetilde{f}(\K)$ is the momentum-space representation of $f(\R)$, and $\dd^4 \GA=\dd^{2}\K\,\dd^{2}\R$ is the four–dimensional phase–space measure.

A simple but important case is the WDF of the fundamental Gaussian beam $\Psi_0(\R)=\pi^{-1/2}\exp(-R^2/2)$. Solving Eq.~\eqref{WDF_def} for $f(\R)=\Psi_0(\R)$ yields
\begin{equation}
\mathcal{W}_0(\GA)= \pi^{-2}\exp(-\H),
\label{W0}
\end{equation}
which is a four–dimensional Gaussian function in phase space. We emphasize that $\mathcal{W}_0$ can be expressed in terms of the three quadratic forms $(\E,\F,\J)$, therefore, $\mathcal{W}_0(\mathbf{H})$.

In this paper, we characterize the WDF of the HzG beams at the waist plane $z = 0$ since the propagation of the WDF through arbitrary ABCD optical systems can then be obtained by applying the usual linear canonical transformations, as shown in Sec.~\ref{SectABCD}.

\section{Normalization of a Helmholtz–Gauss beam} \label{Normalization of a HzG wave}

Before we proceed to calculate the WDF of the HzG beams $U(\R;\k)$, we need to find a general normalization scheme of the beams if the marginal relations, Eqs.~\eqref{marginals}, are to hold.  

Recalling the plane-wave expansion in Eq.~\eqref{PW_exp_norm}, we have
\begin{multline}
U(\R;\k)= N\sqrt{\frac{e^\sigma}{\pi}}e^{-R^{2}/2} \\
\times \int_{-\pi}^{\pi} \frac{\dd\phi}{2\pi}\psi(\phi)\exp\left[\ii\k(X\cos\phi+Y\sin\phi)\right].
\label{HzG_wave}
\end{multline}
We now expand the spectral function on the interval $(-\pi,\pi]$ in a complex Fourier series \eqref{Fourier_psi}
\begin{equation}
\psi(\phi)=\sum_{n\in\mathbb{Z}} \! c_{n}\mathrm{e}^{\ii n\phi}=\sum_{n\in\mathbb{Z}} \! c_{n}\ii^{n}\psi_n^{B}(\phi),
\label{Fourier_Series}
\end{equation}
and use the BG family, Eq.~\eqref{BG_def}, as an orthonormal basis to expand HzG waves, we get
\begin{equation}
U(\R;\k) = N \sum_{n\in\mathbb{Z}} c_{n}\ii^{n}\sqrt{I_{n}(\sigma)} \BG_{n}(\R;\k).
\label{BG expansion}
\end{equation}
Since the BG waves are orthonormal, we obtain
\begin{equation}
|N|^{-2} =  \sum_{n\in\mathbb{Z}} |c_{n}|^{2} I_{n}(\sigma).
\label{normalization}
\end{equation}
Thus, once the Fourier coefficients $c_{n}$ of the spectral function $\psi(\phi)$ are known, the normalization of any HzG wave (up to a phase) follows immediately from Eq.~\eqref{normalization}. This expression is the first important result of this work, it provides a unified normalization scheme that applies to any HzG beam. Similar expressions for the normalization constants of Mathieu-Gauss beams have been reported in Ref.~\cite{Gutierrez-Vega:07}, and for Weber–Gauss beams in Ref.~\cite{Rodr_guez_Lara_2010}. 

The series in Eq.~\eqref{normalization} converges rapidly. For large $|n|$, the modified Bessel function satisfies $I_n(\sigma)\sim(\sigma/2)^{|n|}/|n|!$, so each term $|c_n|^{2} I_n(\sigma)$ decays essentially like $1/|n|!$, provided the coefficients $c_n$ do not decay faster, which would further improve the convergence.

\section{General expression and symmetry properties of the WDF of HzG beams}
\label{sec:general_HzG_WDF}

The WDF of an HzG beam is derived by substituting Eq.~\eqref{HzG_norm_wave} into Eq.~\eqref{WDF_def} and evaluating the integral. For arbitrary HzG beams, obtaining a simple closed-form expression for the WDF is practically impossible. However, for the BG family, we derived a series representation of its WDF in Ref.~\cite{Dominguez-Cruz2025} by expanding BG waves into plane waves. In this section, we generalize that approach to obtain analytical expressions for the WDF of any arbitrary HzG wave. In subsequent sections, we apply this formalism to determine the WDF of the Mathieu-Gauss, parabolic-Gauss, cosine-Gauss, and sine-Gauss beams.

\subsection{General expression}

Beginning with the plane-wave expansion in Eq.~\eqref{HzG_wave} and substituting into the WDF definition, Eq.~\eqref{WDF_def}, we show in Appendix~\ref{Appendix A} that the WDF of an HzG beam can be determined by the series
\begin{equation}
\WF^{U}(\GA) = \WF_{0}(\GA) \sum_{\ell\in\mathbb{Z}} I_{\ell}(-\sigma)\mathcal{S}_{\ell}^{U}(\GA),
\label{General_WDF}
\end{equation}
where $\WF_0(\GA)$ is the WDF of the fundamental Gaussian beam \eqref{W0}, and 
\begin{equation}
\mathcal{S}_{\ell}^{U}\equiv  \left| N\mathcal{A}_{\ell}^{U}\right|^2=\frac{\left| \sum_{n}c_{n}\Q ^{n+\ell}I_{n+\ell}(\k \C )\right|^2}{\sum_{n} |c_{n}|^{2} I_{n}(\sigma)},
\label{spectral_weights_def}
\end{equation}
with $N$ being the normalization constant \eqref{normalization}, $c_n$ being the Fourier coefficients of the angular spectrum $\psi(\phi)$,  and $\Q $ and $\C $ being phase-space functions given by
\begin{equation}\label{QC_defs}
    \Q  \equiv \frac{(U-Y)+\ii(X+V)}{\C},
    \qquad
    \C \equiv  \sqrt{\L+\ii\D}. 
\end{equation}
where $\L$ and $\D$ are the Lagrangian \eqref{Lagrangian} and the position-momentum dot product \eqref{Dot product}, respectively. 

We refer to the quantities $\mathcal{S}_{\ell}^{U}(\GA)$ as \textit{spectral weights}.  
For later purposes, it is convenient to define the amplitude $\mathcal{A}_{\ell}^{U}$ as the sum inside the absolute value in the numerator of Eq.~\eqref{spectral_weights_def}. Note that any scaling factor independent of the summation index $n$ multiplying the coefficients $c_n$ is canceled when constructing $\mathcal{S}_{\ell}^{U}$. 

Equation~\eqref{General_WDF} is a fundamental result of this work; it provides a compact and unified expression for the WDF of an arbitrary HzG wave in terms of a series involving modified Bessel functions of the first kind. In practice, once the spectral function $\psi(\phi)$ is determined, the calculation of the HzG WDF reduces to determining its Fourier coefficients $c_n$.

Furthermore, the $\ell$-sum (without $N$) in Eq.~\eqref{General_WDF} is rapidly convergent since we have $\left|\mathcal{A}_{\ell}\right|^{2}\sim 1/(|\ell|!)^{2}$ and $I_\ell(\sigma)\sim 1/|\ell|!$, so each term in the $\ell$–sum decays roughly as $1/(|\ell|!)^{3}$. 

To obtain more insight of Eq.~\eqref{General_WDF}, we write $\Q$ and $C$ in polar form in terms of the Hamiltonian $\H$ and angular momentum $\J$ as 
\begin{equation}
    \C = (\H^2-\J^2)^{1/4} e^{\ii\beta}, \quad  \Q = \left(\frac{\H+\J}{\H-\J}\right)^{1/4} e^{\ii(\alpha-\beta)}, 
     \label{polar Q}
\end{equation}
where
\begin{equation}
    \hspace{-1mm} \alpha \equiv \arg \left([U-Y]+\ii[X+V]\right), \quad \beta \equiv \tfrac{1}{2}\arg(\L+\ii\D).
\end{equation}
It follows that (away from the removable singularities $\H^2-\J^2=0$ (where $\C=0$) and $\H+\J=0$ [where $(U-Y)+\ii(X+V)=0$, see Appendix~\ref{Appendix B}]), the HzG WDF may be regarded as a function of
\begin{subequations}
\begin{gather} \label{alternative_params}
    \WF^{U}=\WF^{U}(\H,\J,\alpha,\beta), \\
    \H \ge 0, \hspace{2mm} |\J| \le \H, \hspace{2mm} \alpha\in(-\pi,\pi], \hspace{2mm} \beta \in \Big(-\frac{\pi}{2},\frac{\pi}{2}\Big],
\end{gather}
\end{subequations}
where the restriction on $\J$ comes from the spherical relation $\H=(\J^2+\E^2+\F^2)^{1/2}$, see Eq.~\eqref{sphere-relations}.

This is in contrast with the WDF of eigenfunctions of the paraxial wave equation, which only depend on the three $SU(2)$ generators $\G=(\E,\F,\J)^{\mathsf T}$~\cite{Dominguez-Cruz:26,P129}, all of which are quadratic in canonical phase-space variables. By comparison, the most general HzG WDF depends on two rotationally invariant quadratic forms, $\H$ and $\J$, and on two phases: $\beta$, constructed from quadratic forms via $\beta=\tfrac12\arg(\L+\ii\D)$, and $\alpha$, which encodes the \emph{linear} phase dependence through $\alpha=\arg \left([U-Y]+\ii[X+V]\right)$ and therefore cannot be expressed using quadratic forms.

\subsection{HzG symmetries in phase space}

Many HzG beams possess symmetry properties that induce corresponding symmetries in phase space through their WDF. In our formalism, these symmetries are encoded in the Fourier coefficients $c_n$ of the angular spectrum. We restrict our attention to symmetry constraints on the Fourier coefficients $c_n$ that leave the normalization functional
\begin{equation}
D[c_n]\equiv|N|^{-2} = \sum_{n\in\mathbb{Z}} |c_n|^{2}I_n(\sigma)
\end{equation}
invariant. More generally, some symmetry constraints determine the coefficients only up to an $n$-independent factor. If $c_n=\lambda c_n'$, then $D[c_n]=|\lambda|^2D[c_n']$ and $\mathcal{A}^{U}_{\ell}[c_n]=\lambda\,\mathcal{A}^{U}_{\ell}[c_n']$. Hence the factor $|\lambda|^2$ cancels in the spectral weights $\mathcal{S}^{U}_{\ell}=D^{-1}|\mathcal{A}^{U}_{\ell}|^{2}$, leaving the WDF unchanged. Our task is to characterize the induced phase-space symmetries implied by such symmetries in the Fourier coefficients.

\paragraph{Spectral conjugation symmetry.}
Suppose that $c_n \propto c_{n}^{*}$ holds. The HzG WDF can be written as
\begin{equation}
\WF^{U}(\GA)=\frac{e^{-\H}}{\pi^2D}\sum_{\ell\in\mathbb{Z}}I_\ell(-\sigma)\left|\sum_{n\in\mathbb{Z}}c_n\,(\Q ^{*})^{\ell+n}I_{\ell+n}(\k \C ^{*})\right|^{2}.
\end{equation}
Thus we seek transformations mapping $\Q \mapsto\Q ^{*}$, $\C \mapsto\C ^{*}$, and $\H\mapsto\H$.
From \eqref{QC_defs}, these are ensured by $(X,V)\mapsto(-X,-V)$, hence
\begin{equation}
\hspace{-2mm} c_n \propto c_{n}^{*}\Longrightarrow \WF^{U}(X,Y,U,V)=\WF^{U}(-X,Y,U,-V).
\label{Spectral conjugation symmetry}
\end{equation}

The analogous transformation $(Y,U)\mapsto(-Y,-U)$ maps $\C \mapsto\C ^{*}$ and leaves $\H$ invariant, but gives
$\Q \mapsto-\Q ^{*}$, so it is not a general symmetry. Formally, if one also sends $\k \mapsto-\k $, then
$I_{\ell+n}(\k \C )\mapsto(-1)^{\ell+n}I_{\ell+n}(\k \C )$, which cancels the factor from
$\Q ^{\ell+n}\mapsto(-\Q ^{*})^{\ell+n}$ while keeping $\sigma=\k ^{2}/2$ invariant. Although $\k \mapsto-\k $ is unphysical, mathematically
\begin{equation}
c_n \propto c_n^{*}\Longrightarrow \WF^{U}(X,Y,U,V;\k )=\WF^{U}(X,-Y,-U,V;-\k ).
\label{Unphysical spectral conjugation symmetry}
\end{equation}

There is, however, a physical special case where the sign flip in $\Q $ drops out without changing $\k $.
Assume $c_n\propto c_n^{*}$ and apply $(Y,U)\mapsto(-Y,-U)$ to
\begin{equation}
\mathcal{A}_\ell^{U}=\sum_{n\in\mathbb{Z}}c_n\,\Q ^{n+\ell}I_{n+\ell}(\k \C ),
\end{equation}
which gives
\begin{equation}
\mathcal{A}_\ell^{U}\longmapsto (-1)^\ell\sum_{n\in\mathbb{Z}}(-1)^n\,c_n^{*}\,(\Q ^{*})^{n+\ell}I_{n+\ell}(\k \C ^{*}).
\end{equation}
Since $\WF^{U}$ depends on $\left|\mathcal{A}_\ell^{U}\right|^{2}$, the factor $(-1)^\ell$ is irrelevant; the only effect is the insertion of $(-1)^n$ in the $n$-sum.
Therefore, if the spectrum has definite index parity,
\begin{equation}
c_n=0 \hspace{2mm}  \text{unless} \hspace{2mm}  n\equiv n_0 \pmod 2, \quad n_0\in\{0,1\},
\label{definite parity c}
\end{equation}
then $(-1)^n=(-1)^{n_0}$ is a global sign and cancels in $\left|\mathcal{A}_\ell^{U}\right|^{2}$. At the spectral level, this condition occurs whenever the angular spectrum is $\pi$-quasiperiodic,
\begin{equation}
    \psi(\phi+\pi)=(-1)^{n_0}\psi(\phi).
\end{equation}

In this case,
\begin{multline}
c_n \propto c_n^{*}\ \ \text{and}\ \ c_n=0\ \text{unless } n\equiv n_0\pmod 2 \\ 
\Longrightarrow \WF^{U}(X,Y,U,V)=\WF^{U}(X,-Y,-U,V),
\end{multline}
in addition to the symmetry of Eq.~\eqref{Spectral conjugation symmetry}.

\paragraph{Even spectral symmetry.}
Next, suppose $c_n \propto c_{-n}$. Writing the HzG WDF explicitly and re-indexing $n\mapsto-n$, we obtain
\begin{equation}
\WF^{U}(\GA)=\frac{e^{-\H}}{\pi^2D}\sum_{\ell\in\mathbb{Z}}I_\ell(-\sigma)\left|\sum_{n\in\mathbb{Z}}c_n\,(\Q ^{-1})^{\ell+n}I_{\ell+n}(\k \C )\right|^{2},
\end{equation}
where we used $I_n(z)=I_{-n}(z)$ and re-indexed $\ell\mapsto-\ell$. We therefore seek transformations mapping $\Q \mapsto\Q ^{-1}$ while leaving $\C $ and $\H$ invariant. From \eqref{QC_defs}, this is ensured by $(Y,V)\mapsto(-Y,-V)$, hence
\begin{equation}
c_n \propto c_{-n}\Longrightarrow \WF^{U}(\GA_x,\GA_y)=\WF^{U}(\GA_x,-\GA_y).
\label{Even spectral symmetry}
\end{equation}

The transformation $(X,U)\mapsto(-X,-U)$ leaves $\C $ and $\H$ invariant but gives $\Q \mapsto-\Q ^{-1}$. As before, one may write the unphysical symmetry
\begin{equation}
\hspace{-2mm} c_n \propto c_{-n}\Longrightarrow \WF^{U}(\GA_x,\GA_y;\k )=\WF^{U}(-\GA_x,\GA_y;-\k ).
\end{equation}
Moreover, if $c_n$ has definite index parity,
\begin{multline}
c_n \propto c_{-n}\ \ \text{and}\ \ c_n=0\ \text{unless}\ n\equiv n_0\ (\mathrm{mod}\ 2) \\
\Longrightarrow
\WF^{U}(\GA_x,\GA_y)=\WF^{U}(-\GA_x,\GA_y),
\end{multline}
in addition to the symmetry in Eq.~\eqref{Even spectral symmetry}.

\paragraph{Conjugate-even spectral symmetry.}
Suppose that $c_n\propto c_{-n}^{*}$. Then
\begin{equation}
\WF^{U}(\GA)=\frac{e^{-\H}}{\pi^2D}\sum_{\ell\in\mathbb{Z}}I_\ell(-\sigma)\left|\sum_{n\in\mathbb{Z}}c_n\,[(\Q ^{*})^{-1}]^{\ell+n}I_{\ell+n}(\k \C ^{*})\right|^{2}.
\end{equation}
We therefore seek transformations mapping $\Q \mapsto(\Q ^{*})^{-1}$, $\C \mapsto\C ^{*}$, and $\H\mapsto\H$.
This is achieved by $(\R,\K)\mapsto(-\R,\K)$, hence
\begin{equation}
c_n\propto c_{-n}^{*}\Longrightarrow \WF^{U}(\R,\K)=\WF^{U}(-\R,\K).
\label{Conjugate-even spectral symmetry}
\end{equation}
As before, the mapping $(\R,\K)\mapsto(\R,-\K)$ transforms $\Q \mapsto-(\Q ^{*})^{-1}$, $\C \mapsto\C ^{*}$, and $\H\mapsto\H$. Hence, we obtain the unphysical symmetry
\begin{equation}
c_n\propto c_{-n}^{*}\Longrightarrow \WF^{U}(\R,\K;\k )=\WF^{U}(\R,-\K;-\k ).
\end{equation}
Moreover, if $c_n$ has definite index parity,
\begin{multline}
c_n\propto c_{-n}^{*}\ \ \text{and}\ \ c_n=0\ \text{unless}\ n\equiv n_0\ (\mathrm{mod}\ 2) \\
\Longrightarrow
\WF^{U}(\R,\K)=\WF^{U}(\R,-\K),
\end{multline}
in addition to the symmetry in Eq.~\eqref{Conjugate-even spectral symmetry}.

\paragraph{Rotational spectral symmetry.} 
Suppose $\psi(\phi)=\psi(\phi+2\pi/N)$. Then the Fourier coefficients satisfy $c_n = e^{\ii (2\pi/N)n}c_n$, which implies $c_n=0$ unless $n\equiv 0 \pmod N$. Defining $\omega\equiv2\pi/N$, the WDF becomes
\begin{equation}
   \WF^{U}(\GA) = \frac{e^{-\H}}{\pi^2D}
   \sum_{\ell \in \mathbb{Z}}I_\ell(-\sigma)
   \left| \sum_{n\in\mathbb{Z}}c_n\left(e^{\ii \omega }\Q \right)^{\ell+n}I_{\ell+n}(\k  \C )  \right|^2,
\end{equation}
where we inserted a phase $e^{\ii \omega \ell}$ inside the $n$-sum. We now must look for a set of transformations that maps $\Q \mapsto e^{\ii \omega }\Q$. This is achieved by a simultaneous rotation of $\omega$ of the vectors $\R$ and $\K$, i.e., $(\R,\K)\mapsto(M_{\omega}\R,M_{\omega}\K)$ where
\begin{equation}
    M_{\omega}=
    \begin{bmatrix}
        \cos \omega & -\sin \omega \\
        \sin \omega & \cos \omega
    \end{bmatrix},
\end{equation}
as can be verified using \eqref{QC_defs} and noting that $\H$ and $\C$ are invariant under this transformation. Hence, we obtain
\begin{multline}
c_n = e^{\ii \omega n}\,c_n \ \text{for all } n\equiv 0 \pmod N \\
\Longrightarrow\WF^{U}(\R,\K)=\WF^{U}\left(M_\omega \R,\;M_\omega \K\right).
\end{multline}
The same symmetry was reached by other methods in Ref.~\cite{WDFKG}.

\paragraph{Global phase-space sign flip.}
Under the inversion $(X,Y,U,V)\mapsto(-X,-Y,-U,-V)$ we have $\H\mapsto\H$, $\C\mapsto\C$, and $\Q \mapsto -\Q$. Therefore, by the same reasoning as before, we require the index parity condition in equation~\eqref{definite parity c}. Hence,
\begin{multline}
 c_n=0\ \text{unless } n\equiv n_0\ (\mathrm{mod}\ 2) \\ 
\Longrightarrow
\mathcal{W}^{U}(\GA)=\mathcal{W}^{U}(-\GA).
\end{multline}
 
Beyond their mathematical structure, the symmetry relations analyzed in this section have direct physical implications. Since the WDF encodes both spatial and momentum information, its symmetries translate into constraints on measurable intensity and angular spectra, effectively reducing the number of independent degrees of freedom required for beam characterization. In particular, symmetry-induced redundancies can simplify modal reconstruction schemes by restricting the admissible Fourier coefficients of the angular spectrum. Moreover, because the WDF transforms covariantly under linear canonical transformations, these symmetries are carried into the corresponding transformed symmetries during propagation through first-order optical systems, providing a useful tool for predicting the evolution of structured beams \cite{Bastiaans1979,dragoman1997}. In this sense, the phase-space symmetries identified here offer practical insight into beam diagnostics, mode engineering, and optical system design \cite{alonso2011wigner,BastiaansCHAPTER}.

In the following sections, we apply the general theory developed in previous sections to derive the WDF for the four fundamental families of HzG beams: BG, Mathieu-Gauss, parabolic-Gauss, and cosine and sine-Gauss. We thus report the WDFs of the MG, PG, CG, and SG beams.

\section{WDF of the Bessel–Gauss beams}

The WDF of the BG beams was thoroughly examined in Ref.~\cite{Dominguez-Cruz2025}. For completeness, in this section, we derive the expression to demonstrate how to apply the general theory. Substituting the Fourier coefficients of the Bessel beams, Eq.~\eqref{cnB}, into the definition of the spectral weights of Eq.~\eqref{spectral_weights_def} gives
\begin{align}
    {\mathcal{S}}^{\BG}_{m,\ell} &= \frac{\left|\Q ^{\ell+m}I_{\ell+m}(\k \C )\right|^{2}}{I_{m}(\sigma)} \nonumber \\
    &=\left(\sqrt{\frac{\H+\J}{\H-\J}}\right)^{\ell+m}  \frac{\left| I_{\ell+m}(\k \C ) \right|^{2}}{I_{m}(\sigma)}.
\label{BG-Spectral-weight}
\end{align}
So, after re-indexing $\ell\mapsto\ell-m$, we get
\begin{multline}
    \WF^{\mathrm{BG}}_m(\GA)= \frac{(-1)^m\WF_{0}(\GA)}{I_{m}(\sigma)}, \\
    \times \sum_{\ell\in\mathbb{Z}}\left(-\sqrt{ \frac{\H+\J}{\H-\J} }\right)^{\ell} I_{\ell-m}(\sigma)\left| I_{\ell}(\k \C ) \right|^{2},
\label{BG WDF}
\end{multline}
which coincides with the single-sum representation of the BG WDF of Ref.~\cite{Dominguez-Cruz2025}.

It is worth noting that, among the four families, $\WF^{\mathrm{BG}}_m(\GA)$ is the only HzG WDF that can be specified entirely by three phase-space parameters, just like the eigenfunctions of the paraxial wave equation. This reduced three–parameter dependence allows many particularly convenient visualizations. For example, in~\cite{Dominguez-Cruz2025} we showed that the BG WDF can be specified by the position and momentum magnitudes along with the sine of the angle between them, namely $\{R,K,S\}$, where $S\in[-1,1]$.

\begin{figure}[t]
    \centering
    \includegraphics[width=1.0\linewidth]{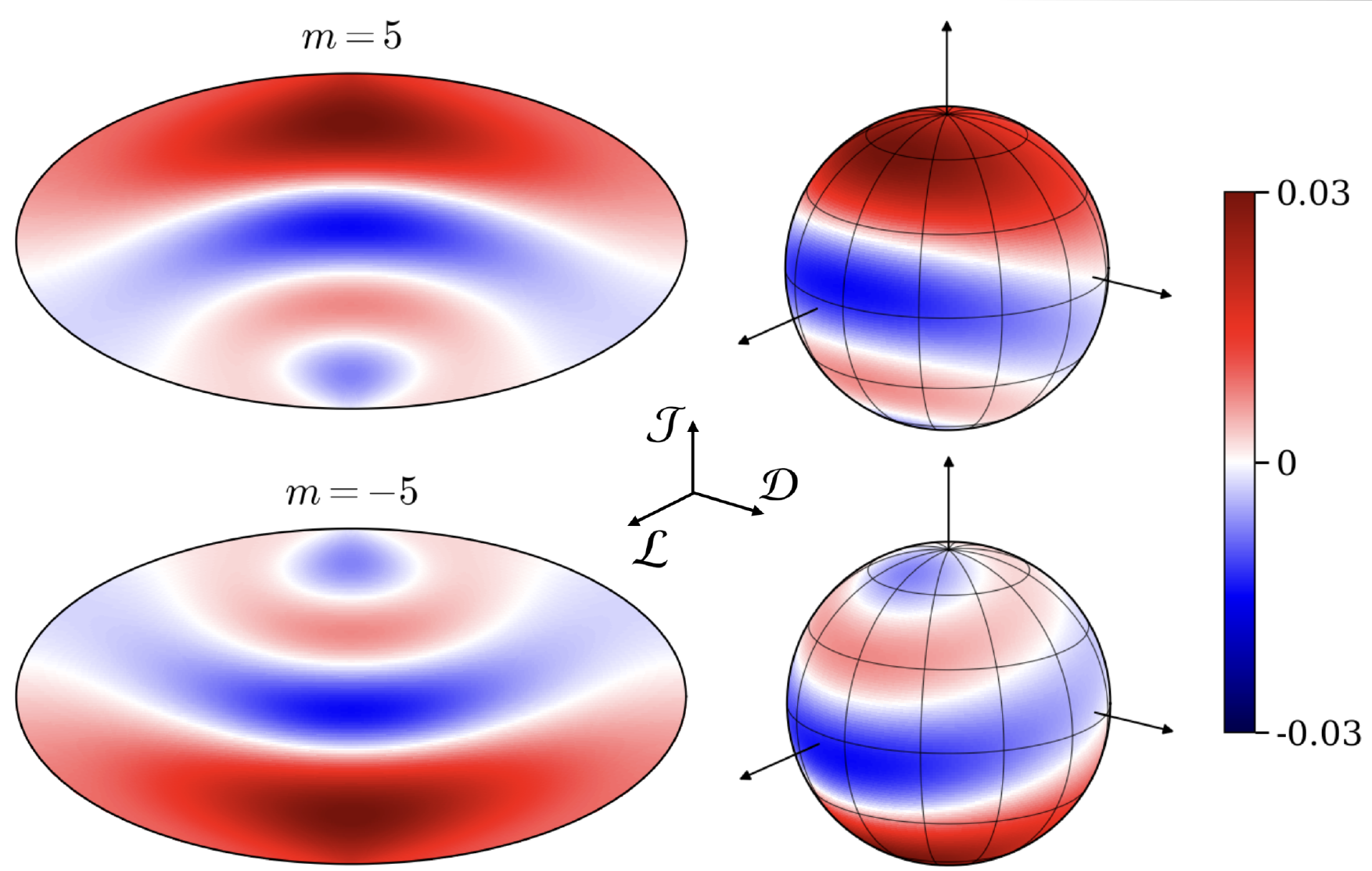} 
    \caption{$\mathcal{W}^{\mathrm{BG}}_{m}(\GA)$ on a two-sphere of constant Hamiltonian radius $\H=3$ for $\k =2$ and $m=\pm5$. The top row corresponds to $m=5$ and the bottom row to $m=-5$. The left column shows Hammer projections of the spherical distributions in the right column onto ellipses (see Ref.~\cite{Dominguez-Cruz:26} for details on the Hammer projection used here).}
    \label{BG-WDF}
\end{figure}

Another set of parameters that describes the BG WDF is $\{\J,\L,\D\}$ since $\H=\sqrt{\J^2+\L^2+\D^2}$. That is, the BG WDF lies on a two-sphere with a radius $\H$ associated with an underlying $SU(1,1)$ structure. A visualization of the BG WDF on a two-sphere of constant $\H$ is presented in Fig.~\ref{BG-WDF} for representative parameters using the same techniques we used for a similar work with Ince-Gauss eigenstates in Ref.~\cite{Dominguez-Cruz:26}. It is clear from the two-sphere representation in the figure and equation~\eqref{BG WDF} that 
\begin{equation}
    \WF^{\mathrm{BG}}_m(\J,\D,\L)=\WF^{\mathrm{BG}}_m(\J,-\D,\L)=\WF^{\mathrm{BG}}_{-m}(-\J,\D,\L),
\end{equation}
that is, the BG WDF is even in $\D$ and invariant under a simultaneous sign change of angular momentum $\J$ and topological charge $m$.

\section{WDF of the Mathieu–Gauss beams}

The WDF of Mathieu-Gauss beams has not been reported for beams with definite parity or for helical beams. In this section, we apply the general theory to derive the WDF of these optical beams and analyze their symmetry properties.

\subsection{Definition of MG beams and their Fourier coefficients}

Mathieu nondiffracting beams arise as separable solutions of Eq.~\eqref{Hz_Eq_norm} in elliptic coordinates $\xi \in [0,\infty)$, and $\eta\in(-\pi,\pi]$ defined as \cite{P02}
\begin{equation}
(X,Y)=\left(\sqrt{\epsilon}\cosh\xi\cos\eta,\;\sqrt{\epsilon}\sinh\xi\sin\eta\right),
\end{equation}
with $\epsilon=2f_0^2/w_0^2$ the ellipticity parameter and $f_0$ the semifocal distance of the elliptic coordinate system. The Gaussian–apodized even and odd MG beams are defined as 
\begin{align}
\mathrm{eMG}_{m}(\R;q) &= N^{m}_{\mathrm{e}}\sqrt{\frac{e^\sigma}{\pi}}\mathrm{e}^{-R^{2}/2}\mathrm{Mc}_{m}^{(1)}(\xi; q)\mathrm{ce}_{m}(\eta;q),
\\[4pt]
\mathrm{oMG}_{m}(\R;q) &= N^{m}_{\mathrm{o}}\sqrt{\frac{e^\sigma}{\pi}}\mathrm{e}^{-R^{2}/2}\mathrm{Ms}_{m}^{(1)}(\xi; q)\mathrm{se}_{m}(\eta;q),
\end{align}
where $m=0,1,2,\dots$ for the even family and $m=1,2,3,\dots$ for the odd family, $q=\epsilon\sigma/2$, and $N^{m}_{\mathrm{e}}$ and $N^{m}_{\mathrm{o}}$ are
normalization constants reported in Ref.~\cite{Gutierrez-Vega:07}. The functions $\mathrm{Mc}_{m}^{(1)}(\xi;q)$ and $\mathrm{Ms}_{m}^{(1)}(\xi;q)$ are the $m$th order even and odd radial Mathieu functions of the first kind~\cite{NISTBOOK,MeixnerBOOK}, while $\mathrm{ce}_{m}(\eta;q)$ and $\mathrm{se}_{m}(\eta;q)$ are the even and odd angular Mathieu functions \cite{P09}.

The nondiffracting Mathieu beams are given by $\mathrm{Mc}_{m}^{(1)}(\xi; q)\mathrm{ce}_{m}(\eta;q)$ and $\mathrm{Ms}_{m}^{(1)}(\xi; q)\mathrm{se}_{m}(\eta;q)$ for the even and odd cases, respectively. Their spectral functions are the angular Mathieu functions multiplied by a phase. For a given order $m$, these functions are divided into four classes according to the parity of $m$ and the even or odd family. Concretely,
\begin{subequations}
    \begin{align}
        \psi_{2n}^{\mathrm{eM}}(\phi,q) &= \ii^{-2n}\mathrm{ce}_{2n}(\phi;q),\\
        \psi_{2n+1}^{\mathrm{eM}}(\phi,q)&= \ii^{-(2n+1)}\mathrm{ce}_{2n+1}(\phi;q),\\
        \psi_{2n+2}^{\mathrm{oM}}(\phi,q)&= \ii^{-(2n+2)}\mathrm{se}_{2n+2}(\phi;q),\\
        \psi_{2n+1}^{\mathrm{oM}}(\phi,q)&= \ii^{-(2n+1)}\mathrm{se}_{2n+1}(\phi;q).
    \end{align}
\end{subequations}

The Fourier coefficients of the angular spectra for the Mathieu beams are particularly easy to obtain, since the angular Mathieu functions admit real Fourier series representations as \cite{P09,Mclachlan}
\begin{subequations}
\begin{align}
    \mathrm{ce}_{2n}(\phi;q)&= \sum_{j=0}^{\infty} A_{2j}^{(2n)}\cos(2j\phi),\\
    \mathrm{ce}_{2n+1}(\phi;q)&= \sum_{j=0}^{\infty} A_{2j+1}^{(2n+1)}\cos\!\left[(2j+1)\phi\right],\\
    \mathrm{se}_{2n+2}(\phi;q)&= \sum_{j=0}^{\infty} B_{2j+2}^{(2n+2)}\sin\!\left[(2j+2)\phi\right],\\
    \mathrm{se}_{2n+1}(\phi;q)&= \sum_{j=0}^{\infty} B_{2j+1}^{(2n+1)}\sin\!\left[(2j+1)\phi\right],
\end{align}
\end{subequations}
where the real Fourier coefficients $A^m= A^m(q)$ and $B^{m}=B^{m}(q)$ encode the information of the order $m$ and parameter $q$. In terms of a complex Fourier expansion, one gets
\begin{subequations} \label{parity MG c's}
\begin{align} 
{}_ec_{j}^{(2n)} &= \frac{\ii^{-2n}}{2}
\begin{cases}
(1+\delta_{j,0})A_{|j|}^{(2n)}, & j \text{ even},\\
0, & j \text{ odd},
\end{cases}
\\[6pt]
{}_ec_{j}^{(2n+1)} & = \frac{\ii^{-(2n+1)}}{2}
\begin{cases}
A_{|j|}^{(2n+1)}, & j \text{ odd},\\
0, & j \text{ even},
\end{cases}
\\[6pt]
{}_oc_{j}^{(2n+2)} &= \frac{\ii^{-(2n+2)}}{2\ii}
\begin{cases}
\mathrm{s}B_{|j|}^{(2n+2)}, & j \text{ even}\neq0 ,\\
0, & j \text{ odd or } j=0,
\end{cases}
\\[6pt]
{}_oc_{j}^{(2n+1)} &= \frac{\ii^{-(2n+1)}}{2\ii}
\begin{cases}
\mathrm{s}B_{|j|}^{(2n+1)}, & j \text{ odd},\\
0, & j \text{ even},
\end{cases}
\end{align}
\end{subequations}
where $\mathrm{s}\equiv\mathrm{sign}(j)$.

\subsection{WDF of the MG beams}

Applying the complex Fourier coefficients in Eq.~\eqref{General_WDF}, the MG WDF takes the form
\begin{equation}
    \mathcal{W}^{\mathrm{pMG}}_{m}(\GA) =\mathcal{W}_0(\GA)  \sum_{\ell\in\mathbb{Z}}I_{\ell}(-\sigma){\mathcal{S}}^{\mathrm{pMG}}_{m,\ell},
\label{MG WDF}
\end{equation}
where $p$ is the parity: even "$\mathrm{e}$" or odd "$\mathrm{o}$", and we have four different cases for the spectral functions, namely

\begin{subequations} \label{MG spectral weights}
\begin{align}
    {\mathcal{S}}^{\mathrm{eMG}}_{2n,\ell} &= \frac{\left|\sum_{j=\mathrm{even}}(1+\delta_{j,0})A_{|j|}\Q ^{\ell+j}I_{\ell+j}(\k \C ) \right|^{2}}{2\sum_{j=0}^{\infty}(1+\delta_{j,0})A_{2j}^{2}I_{2j}(\sigma)},
\\
{\mathcal{S}}^{\mathrm{eMG}}_{2n+1,\ell} &=  \frac{\left|\sum_{j=\mathrm{odd}}A_{|j|}\Q ^{\ell+j}I_{\ell+j}(\k \C )\right|^{2}}{2\sum_{j=0}^{\infty}A_{2j+1}^{2}I_{2j+1}(\sigma)},
\\
{\mathcal{S}}^{\mathrm{oMG}}_{2n+2,\ell} &= \frac{\left|\sum_{ j=\mathrm{even}}\mathrm{s}B_{|j|}\Q ^{\ell+j}I_{\ell+j}(\k \C )\right|^{2}}{2\sum_{j=0}^{\infty}B_{2j+2}^{2}I_{2j+2}(\sigma)},
\\
{\mathcal{S}}^{\mathrm{oMG}}_{2n+1,\ell}&=  \frac{\left|\sum_{j=\mathrm{odd}}\mathrm{s}B_{|j|}\Q ^{\ell+j}I_{\ell+j}(\k \C )\right|^{2}}{2\sum_{j=0}^{\infty}B_{2j+1}^{2}I_{2j+1}(\sigma)}.
\end{align}
\end{subequations}
Here, we dropped the $m$ superscript of the Mathieu coefficients $A^m$ and $B^m$ to avoid clutter since it can be inferred from context, and we expressed the sums in the denominator resulting from $N$ in Eq.~\eqref{normalization} from $0$ to $\infty$ by exploiting the symmetry of the terms. Note that the denominators of Eqs.~\eqref{MG spectral weights} may be taken outside of the sum in Eq.~\eqref{MG WDF}.

\subsection{Symmetries}

\begin{figure}[t]
    \centering
    \includegraphics[width=.8\linewidth]{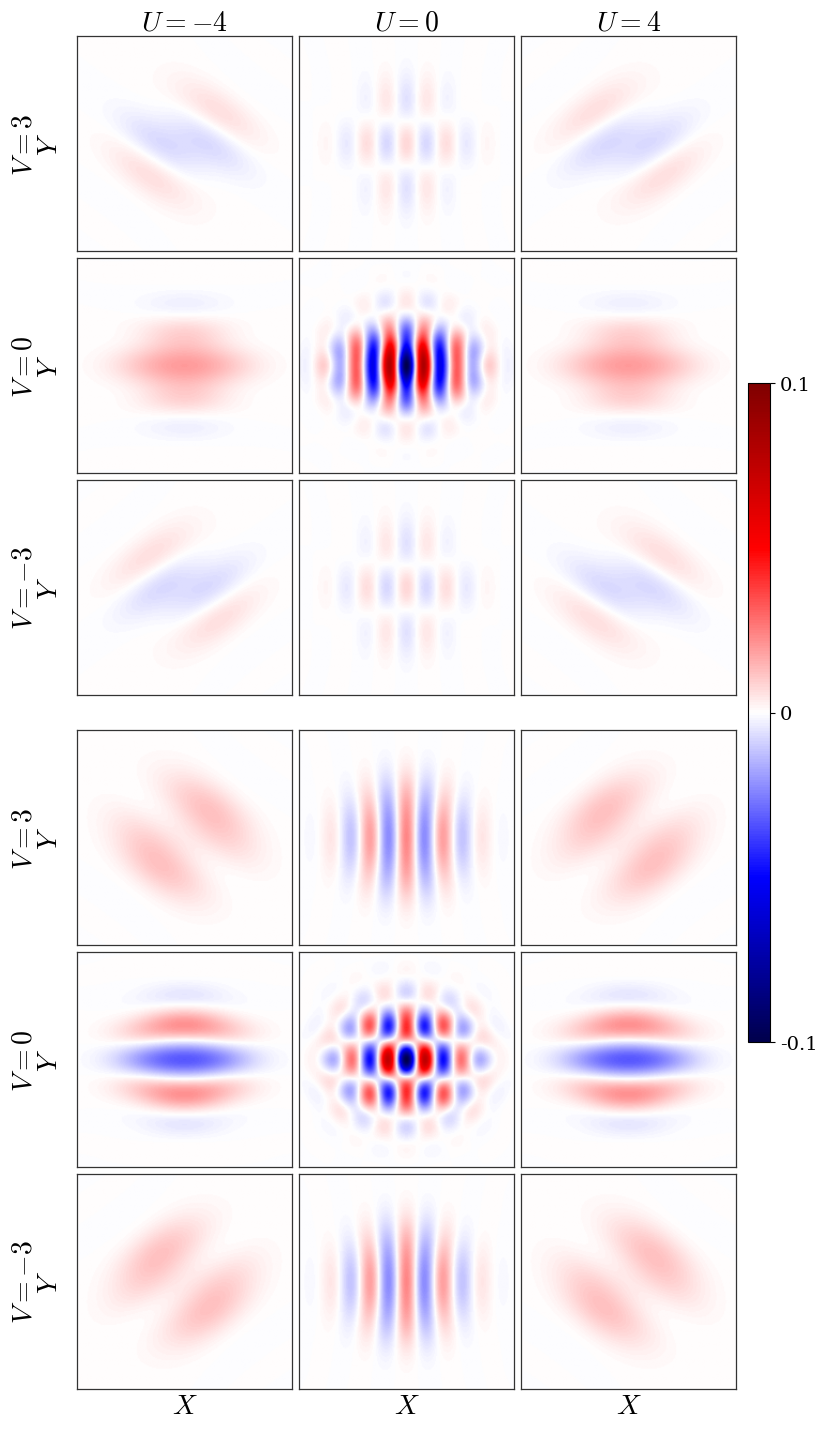} 
\caption{Wigner distribution function $\mathcal{W}^{\mathrm{pMG}}_{m}(X,Y)$ of the parity Mathieu-Gauss beam $\mathrm{pMG}_{m}(\R)$ of order $m=5$ with $\k =5$ and $\epsilon=2$, shown for the nine momentum-space points $\K=(U,V)$ with $U\in\{-4,0,4\}$ and $V\in\{3,0,-3\}$. The top and bottom galleries correspond to the even beam $\mathrm{eMG}_{5}(\R)$ and the odd beam $\mathrm{oMG}_{5}(\R)$, respectively. Each panel is shown for $(X,Y)\in[-2,2]^2$.}
  \label{MG-parity}
\end{figure}

To look for symmetries of Eq.~\eqref{MG WDF}, we analyze symmetries of the Fourier coefficients. We find that they satisfy 
\begin{subequations}\label{Fourier_Mathieu_symmetry}
    \begin{align} 
{}_{p}c_{j}^{m} &= (-1)^{m+\delta_{\mathrm{o},p}}\,{\left({}_{p}c_{j}^{m}\right)}^{*}, 
\\
{}_{p}c_j^{m} &= (-1)^{\delta_{\mathrm{o},p}}\,{}_{p}c_{-j}^{m}, 
\\
{}_{p}c_j^{m} &= (-1)^{m}\left({}_{p}c_{-j}^{m}\right)^{*}.
\end{align}
\end{subequations}
Here we have defined the parity symbol $p\in\{\mathrm{e},\mathrm{o}\}$. Notice that these relations are precisely of the type of Eqs. \eqref{Spectral conjugation symmetry}, \eqref{Even spectral symmetry}, and \eqref{Conjugate-even spectral symmetry} respectively. However, given equations~\eqref{parity MG c's}, we see that the Mathieu Fourier coefficients obey the definite parity condition~\eqref{definite parity c}; hence, we obtain the extended symmetry relations
\begin{alignat}{2} \label{parity_MG_symmetries}
  & ~\mathcal{W}^{\mathrm{pMG}}_{m}(X,Y,U,V)    & = \mathcal{W}^{\mathrm{pMG}}_{m}(-X,Y,U,-V), \notag \\
= & ~\mathcal{W}^{\mathrm{pMG}}_{m}(X,-Y,-U,V)  & = \mathcal{W}^{\mathrm{pMG}}_{m}(-X,Y,-U,V), \notag \\
= & ~\mathcal{W}^{\mathrm{pMG}}_{m}(X,-Y,U,-V)  & = \mathcal{W}^{\mathrm{pMG}}_{m}(-X,-Y,U,V), \notag \\
= & ~\mathcal{W}^{\mathrm{pMG}}_{m}(X,Y,-U,-V). &
\end{alignat}
One consequence of these symmetries is that if any one of the variables $X,Y,U,V$ is zero, then $\mathcal{W}^{\mathrm{pMG}}_{m}(X,Y,U,V)$ is even in each variable independently. We can visualize these symmetries in Fig.~\ref{MG-parity}, which shows the Wigner distribution of the even (top block) and odd (bottom block) MG waves
of order $m=5$ with $\epsilon=2$ and $\k=5$ on the $(X,Y)$ plane for several fixed values of the momentum vector $\mathbf{K}=(U,V)$. 

It is also worth noting that the symmetry relations in \eqref{parity_MG_symmetries} close within a single beam: they map $\mathcal{W}^{\mathrm{pMG}}_{m}$ onto itself, without coupling to different orders $m$ or to the opposite parity family. In phase-space terms, parity MG beams therefore exhibit a particularly rigid discrete reflection structure, which is the Wigner-space manifestation of their high degree of symmetry.

\subsection{Helical Mathieu-Gauss beams}

We can also form helical Mathieu-Gauss (HMG) beams from the even and odd Mathieu-Gauss beams, we have
\begin{equation}
    \mathrm{HMG}_{m}^{\pm}=\frac{1}{\sqrt{2}}\left(\mathrm{eMG}_{m}\pm \ii\,\mathrm{oMG}_{m}\right),
\label{HMG wave}
\end{equation}
so the complex Fourier coefficients are clearly
\begin{equation}\label{HMG_c}
    {}_{\pm}c_j^{ m}=\frac{1}{\sqrt{2}}\left(N^{m}_{\mathrm{e}}\,  {}_{\mathrm{e}}c_j^m\pm \ii \,N^{m}_{\mathrm{o}} \,_{\mathrm{o}}c_j^m\right),
\end{equation}
and since Eq.~\eqref{HMG wave} is already normalized (one could also plug $_{\pm}c_j^{ m}$ into Eq.~\eqref{normalization} and see $|N^m_{\pm}|=1$), the spectral function is simply
\begin{equation}
    {\mathcal{S}}^{\mathrm{\pm HMG}}_{m,\ell}=\left|\sum_{j\in\mathbb{Z}} {}_{\pm}c_j^{m} \Q^{j+\ell} I_{j+\ell}(\k \C) \right|^2.
\end{equation}

\begin{figure}[t]
    \centering
    \includegraphics[width=0.8\linewidth]{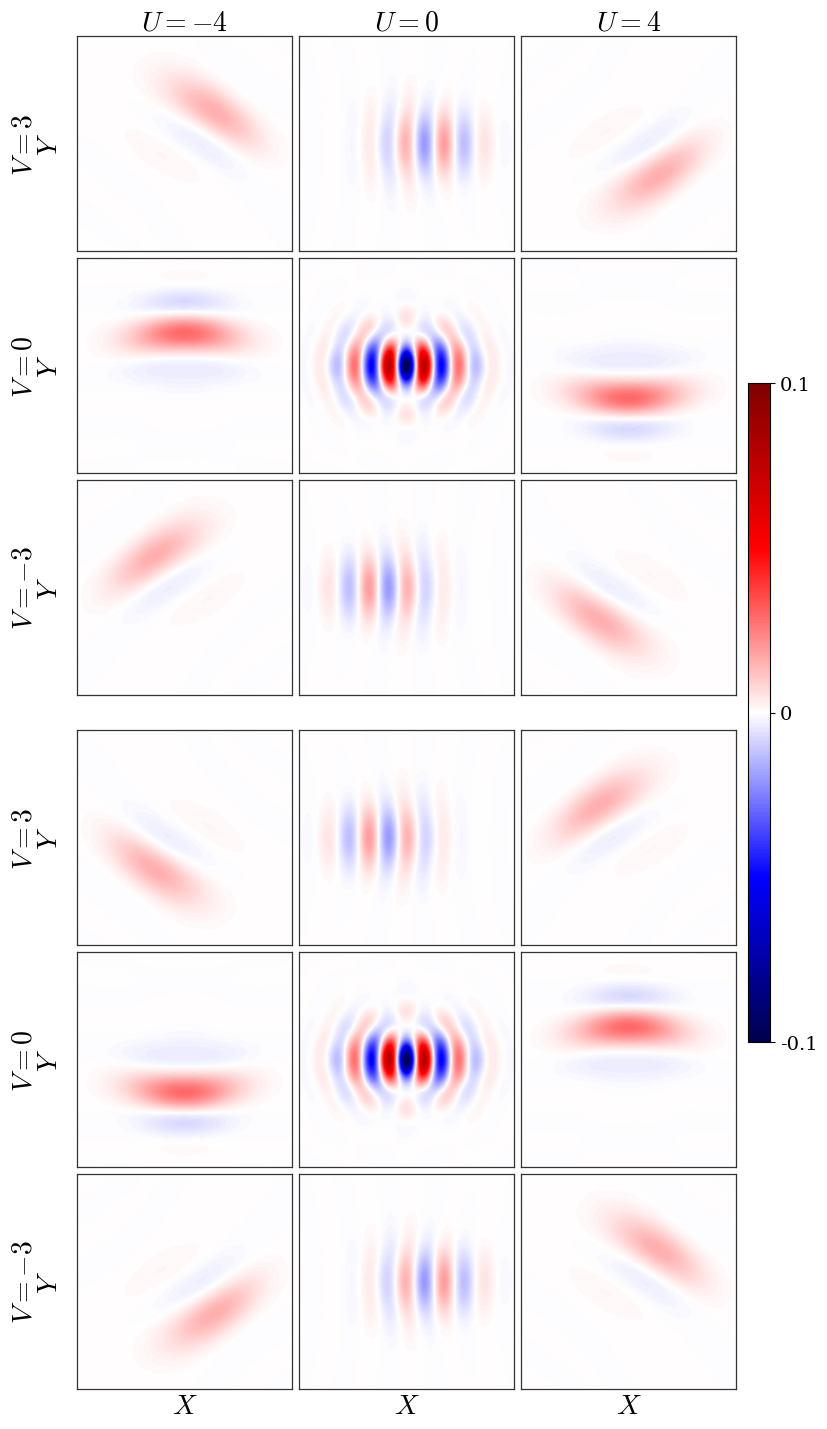} 
    \caption{Wigner distribution function $\mathcal{W}^{\mathrm{HMG\pm }}_{m}(X,Y)$ of the helical Mathieu-Gauss wave $\mathrm{HMG}_{m}^{\pm}(\R)$ of order $m=5$ with $\k =5$ and $\epsilon=2$, shown for the nine momentum-space points $\K=(U,V)$ with $U\in\{-4,0,4\}$ and $V\in\{3,0,-3\}$.  The top and bottom galleries correspond to the positive helical beam $\mathrm{HMG}^{+}_{5}(\R)$ and negative helical beam $\mathrm{HMG}^{-}_{5}(\R)$, respectively.  Each panel is shown for $(X,Y)\in[-2,2]^2$.}
  \label{MG-Helicity}
\end{figure}

Using the parity MG complex Fourier coefficients symmetries, Eqs.~\eqref{Fourier_Mathieu_symmetry}, the helical Mathieu ones satisfy
\begin{subequations}\label{Fourier_hel_Mathieu_symmetry}
    \begin{align} 
{}_{\pm}c_j^{m} &= (-1)^m\left({}_{\pm}c_{j}^{m}\right)^{*}, 
\\
{}_{\pm}c_{j}^{m} &=  {}_{\mp}c_{-j}^{m},
\\
{}_{\pm}c_j^{m} &= (-1)^m\left({}_{\mp}c_{-j}^{m}\right)^{*}
\end{align}
\end{subequations}
Moreover, the helical Mathieu coefficients obey the same index-parity selection rule~\eqref{definite parity c} as the parity MG spectra, namely ${}_{\pm}c_j^{m}=0$ unless $j\equiv m \ (\mathrm{mod}\ 2)$; hence, we have the extended phase-space symmetries
\begin{alignat}{2} 
  & ~\mathcal{W}^{\mathrm{HMG}\pm}_{m}(X,Y,U,V)    & = \mathcal{W}^{\mathrm{HMG}\pm}_{m}(-X,Y,U,-V), \notag \\
= & ~\mathcal{W}^{\mathrm{HMG}\pm}_{m}(X,-Y,-U,V)  & = \mathcal{W}^{\mathrm{HMG}\mp}_{m}(-X,Y,-U,V), \notag \\
= & ~\mathcal{W}^{\mathrm{HMG}\mp}_{m}(X,-Y,U,-V)  & = \mathcal{W}^{\mathrm{HMG}\mp}_{m}(-X,-Y,U,V), \notag \\
= & ~\mathcal{W}^{\mathrm{HMG}\mp}_{m}(X,Y,-U,-V). &
\end{alignat}
In contrast with the parity MG case---where the symmetry relations close within a fixed parity family and never couple even and odd WDFs---reflections like $(\R,\K)\mapsto(-\R,\K)$, $(\R,\K)\mapsto(\R,-\K)$, $(\GA_x,\GA_y)\mapsto(-\GA_x,\GA_y)$, and $(\GA_x,\GA_y)\mapsto(\GA_x,-\GA_y)$ relate HMG beams with opposite helicity. 

To compare the helical MG WDF with the parity case and visualize its symmetries, we plot the WDF of the positive-helicity (top block) and negative-helicity (bottom block) MG waves in Fig.~\ref{MG-Helicity} with the same parameters as Fig.~\ref{MG-parity}.

Finally, it is easy to prove that the parity pair and helical pair are related in phase space as
\begin{equation}
    \mathcal{W}^{\mathrm{HMG}+}_{m}+\mathcal{W}^{ \mathrm{HMG}-}_{m}=\mathcal{W}^{\mathrm{eMG}}_{m}+\mathcal{W}^{\mathrm{oMG}}_{m}.
\end{equation}

\section{WDF of the  parabolic–Gauss beams}

The WDF of parabolic-Gauss beams has not been reported for beams with definite parity or for complex traveling beams. In this section, we apply the general theory to derive the WDF of these optical beams and analyze their symmetry properties. 

\subsection{Definition of PG beams and their Fourier coefficients}

Parabolic nondiffracting beams arise as separable solutions of Eq.~\eqref{Hz_Eq_norm} in parabolic coordinates $\chi\in[0,\infty)$ and $\tau\in(-\infty,\infty)$ defined as  \cite{P12} 
\begin{equation}
(X,Y)=\left(\frac{\chi^{2}-\tau^{2}}{2},\;\tau\chi\right).
\end{equation}
The even and odd PG beams at $z=0$ are then given by 
\begin{multline}
    \mathrm{ePG}(\R;a) = N_{\mathrm{e}}^{a}\sqrt{\frac{e^\sigma}{\pi}}\mathrm{e}^{-R^{2}/2}\frac{|\Gamma_{1}|^{2}}{\pi\sqrt{2}} \\ 
    \times \mathrm{Pe}\!\left(\sqrt{2\k }\chi;a\right)\mathrm{Pe}\!\left(\sqrt{2\k }\tau;-a\right), 
    \label{even_PG}
\end{multline}
\begin{multline}
    \mathrm{oPG}(\R;a) = N_{\mathrm{o}}^{a}\sqrt{\frac{e^\sigma}{\pi}}\mathrm{e}^{-R^{2}/2}\frac{2|\Gamma_{3}|^{2}}{\pi\sqrt{2}} \\
    \times \mathrm{Po}\!\left(\sqrt{2\k }\chi;a\right)\mathrm{Po}\!\left(\sqrt{2\k }\tau;-a\right), 
    \label{odd_PG}
\end{multline}
where $\Gamma_1$ and $\Gamma_3$ are shorthands for the Gamma functions
\begin{equation}
\Gamma_{1}=\Gamma\!\left(\frac{1}{4}+\frac{\ii a}{2}\right), \qquad \Gamma_{3}=\Gamma\!\left(\frac{3}{4}+\frac{\ii a}{2}\right),
\label{Gammas 1 and 3}
\end{equation}
$N_{e}$, $N_{o}$ are normalization constants that we compute in this work, and $\mathrm{Pe}$ and $\mathrm{Po}$ are the even- and odd-parity solutions of the parabolic–cylinder differential equation
\begin{equation}
\left[\frac{\mathrm{d}^{2}}{\mathrm{d} z^{2}}+\left(\frac{z^{2}}{4}-a\right)\right]\mathrm{P}(z;a)=0,
\end{equation}
with the real eigenvalue $a\in \mathbb{R}$.

The ideal nondiffracting even and odd parabolic beams have angular spectral functions \cite{P12}
\begin{subequations}
\begin{align}
\psi^{\mathrm{Pe}}(\phi;a) &= \sqrt{\frac{\pi}{|\sin\phi|}} \left|\tan\frac{\phi}{2}\right|^{\ii a},
\label{ePG}
\\[4pt]
\psi^{\mathrm{Po}}(\phi;a) &= -\ii\,\mathrm{sign}(\phi)\psi^{\mathrm{Pe}}(\phi;a).
\label{oPG}
\end{align}
Note that Eqs.~\eqref{ePG} and~\eqref{oPG} are even and odd in $\phi$, respectively.
\end{subequations}

Starting from the even and odd spectral functions $\psi^{\mathrm{Pe}}(\phi;a)$, Eq.~\eqref{ePG}, and $\psi^{\mathrm{Po}}(\phi;a)$, Eq.~\eqref{oPG}, we need to find
\begin{subequations} \label{c_PG_int}
    \begin{align}
            c_n^{\mathrm{Pe}}&=\sqrt{\pi}\int_{-\pi}^{\pi}\frac{\dd\phi}{2\pi}e^{-\ii n\phi}\frac{\left|\tan(\phi/2) \right|^{\ii a}}{\sqrt{\left| \sin\phi \right|}},\\
            c_n^{\mathrm{Po}}&=-\ii\sqrt{\pi}\int_{-\pi}^{\pi}\frac{\dd\phi}{2\pi}e^{-\ii n\phi}\mathrm{sign}(\phi)\frac{\left|\tan(\phi/2) \right|^{\ii a}}{\sqrt{\left| \sin\phi \right|}}.
    \end{align}
\end{subequations}
As we have shown in Ref.~\cite{DominguezCruz2026}, these integrals can be evaluated analytically in terms of the hypergeometric function ${}_3F_2$, we have
\begin{subequations}
\label{coefs_hypergeom}
\begin{align}
c_n^{\mathrm{Pe}} &=\frac{|\Gamma_1|^2}{\sqrt{2}\pi}\,
{}_3F_2\!\left(
\begin{matrix}
-n,\ n,\ \frac{1}{4}+\frac{\ii a}{2}\\[2pt]
1/2,\ 1/2
\end{matrix};1\right),  \label{Even PG c_n}
\\[6pt]
c_n^{\mathrm{Po}} &=-\frac{\sqrt{8}\,n\,|\Gamma_3|^2}{\pi}\,
{}_3F_2\!\left(
\begin{matrix}
1-n,\ 1+n,\ \frac{3}{4}+\frac{\ii a}{2}\\[2pt]
3/2,\ 3/2
\end{matrix};1\right). \label{OddPGc_n}
\end{align}
\end{subequations}
Although Eqs.~\eqref{coefs_hypergeom} provide compact closed-form expressions, their direct numerical evaluation requires computing a hypergeometric function for each value of the index $n$. In Ref.~\cite{DominguezCruz2026}, we also derived an equivalent recurrence-based construction for these coefficients. This recursive approach bypasses repeated hypergeometric evaluations, thereby providing a more efficient and numerically convenient method for generating the coefficient sequences.

\subsection{WDF of the PG beams}
Equations \eqref{Even PG c_n} and~\eqref{OddPGc_n} generate the normalization constants $N_{\mathrm{e}}^{a}$ and $N_{\mathrm{o}}^{a}$ of Eqs.~\eqref{even_PG} and~\eqref{odd_PG} through Eq.~\eqref{normalization} and the even and odd PG WDF through Eq.~\eqref{General_WDF}. Namely, 
\begin{equation}
\mathcal{W}^{\mathrm{PG}}_a(\GA;\k)
=\mathcal{W}_0(\GA) \sum_{\ell \in \mathbb{Z}}I_{\ell}(-\sigma){\mathcal{S}}^{\mathrm{PG}}_{a,\ell},
\label{PG WDF}
\end{equation}
with 
\begin{equation}
    {\mathcal{S}}^{\mathrm{PG}}_{a,\ell}=\frac{\left|\sum_{n}{c}_n^{\mathrm{P}}\Q ^{n+\ell}I_{n+\ell}(\k \C )\right|^2}{\sum_{n=0}^{\infty}(2-\delta_{n,0})\left|{c}_n^{\mathrm{P}}\right|^2I_{n}(\sigma)},
\end{equation}
where ${c}_n^{\mathrm{P}}$ denotes either ${c}_n^{\mathrm{Pe}}$ or ${c}_n^{\mathrm{Po}}$ depending on whether the even or odd PG family is considered. We also exploited the symmetries of the parabolic Fourier coefficients to express the normalization sum over the interval from zero to infinity.  

\subsection{Symmetries}

From Eqs.~\eqref{coefs_hypergeom}, we find that for any value of $a\in\mathbb{R}$
\begin{equation} \label{re-im}
c_n^{\mathrm{Pe}} \in
\begin{cases}
\mathbb{R},   & n\ \text{even},
\\[4pt]
\mathbb{I}, & n\ \text{odd},
\end{cases}
\qquad
c_n^{\mathrm{Po}} \in
\begin{cases}
\mathbb{I}, & n\ \text{even},
\\[4pt]
\mathbb{R}, & n\ \text{odd},
\end{cases}
\end{equation}
and the symmetry relations
\begin{subequations} \label{c symmetries}
\begin{align}
         c_n^{\mathrm{P}}(a)&=\left[c_n^{\mathrm{P}}(-a)\right]^{*}, \\ 
         c_n^{\mathrm{P}}(a) &= (-1)^{\delta_{\mathrm{o},p}}c_{-n}^{\mathrm{P}}(a)\\
         c_n^{\mathrm{P}}(a)&=(-1)^{\delta_{\mathrm{o},p}}\left[c_{-n}^{\mathrm{P}}(-a)\right]^{*}.
\end{align}
\end{subequations}
Here we have $p\in\{\mathrm{e},\mathrm{o}\}$. Note that we recover some of the symmetries discussed in the general HzG WDF symmetry section, provided we also change $a \mapsto-a$ for the complex conjugation symmetry and the conjugate-even spectral symmetry. Unlike the MG case, the conditions in Eq.~\eqref{re-im} spoil the definite index parity selection rule of equation~\eqref{definite parity c}. Hence, we obtain a more limited set of symmetries
\begin{align} 
\mathcal{W}^{\mathrm{pPG}}_{a}(X,Y,U,V)    & = \mathcal{W}^{\mathrm{pPG}}_{-a}(-X,Y,U,-V), \notag \\
=\mathcal{W}^{\mathrm{pPG}}_{a}(X,-Y,U,-V) & = \mathcal{W}^{\mathrm{pPG}}_{-a}(-X,-Y,U,V).
\end{align}
Note that the parity PG WDF symmetries do not mix parities but do mix beams with opposite eigenvalue $a$. Furthermore, one can obtain an extended set of mathematical (not physically realizable) symmetries if one allows $\k$ to be negative:
\begin{alignat}{2} 
  & ~\mathcal{W}^{\mathrm{pPG}}_{a}(X,Y,U,V;\k)      & = \mathcal{W}^{\mathrm{pPG}}_{-a}(-X,Y,U,-V;\k), \notag \\
= & ~\mathcal{W}^{\mathrm{pPG}}_{-a}(X,-Y,-U,V;-\k)  & =\mathcal{W}^{\mathrm{pPG}}_{a}(X,-Y,U,-V;\k),  \notag \\
= & ~\mathcal{W}^{\mathrm{pPG}}_{a}(-X,Y,-U,V;-\k)   & = \mathcal{W}^{\mathrm{pPG}}_{-a}(-X,-Y,U,V;\k), \notag \\
= & ~\mathcal{W}^{\mathrm{pPG}}_{-a}(X,Y,-U,-V;-\k). &
\end{alignat}

\begin{figure}[t]
    \centering
    \includegraphics[width=0.8\linewidth]{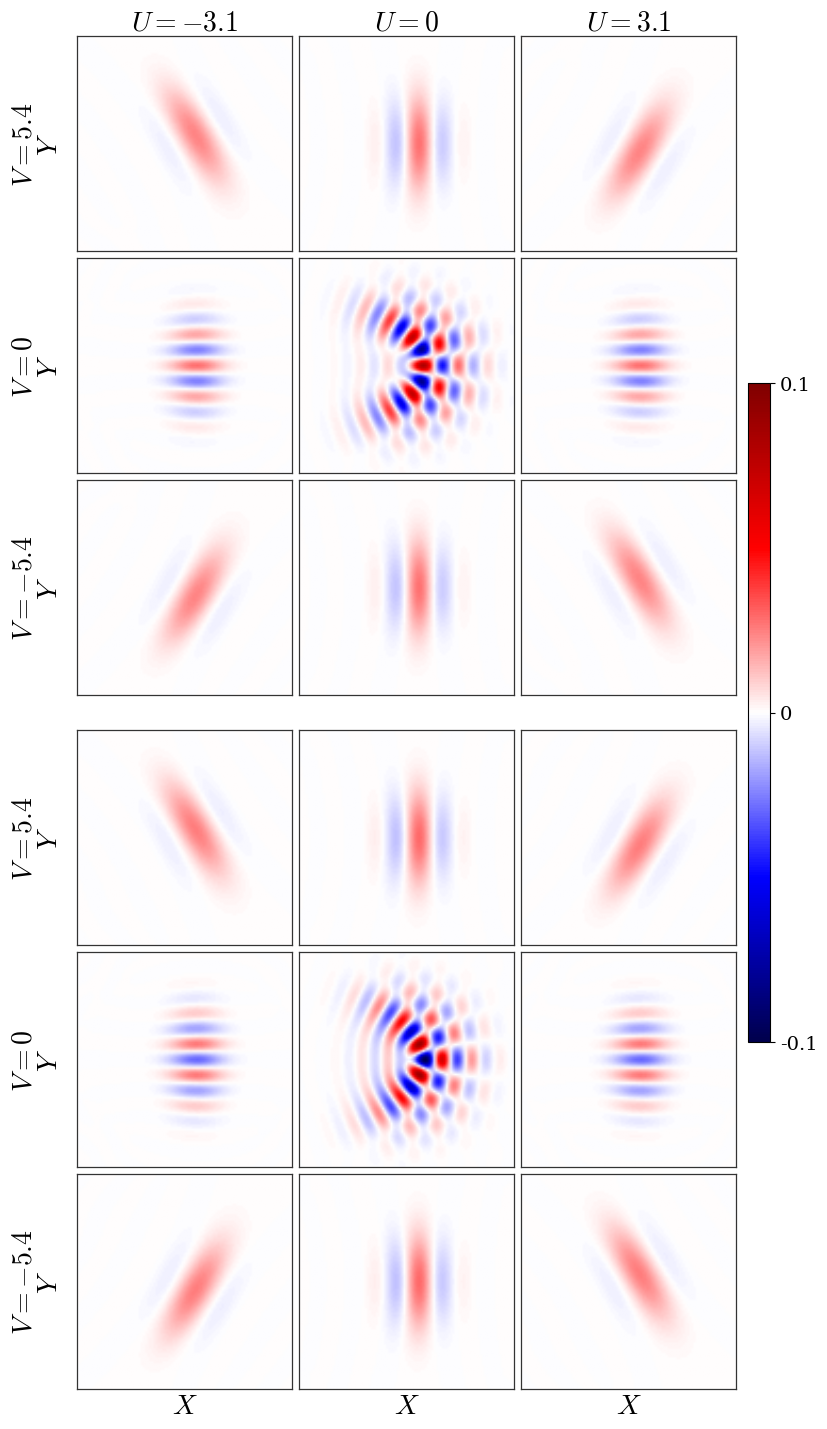} 
    \caption{Wigner distribution function $\mathcal{W}^{\mathrm{PG}}(X,Y)$ of the even and odd parabolic–Gauss wave $\mathrm{PG}(\mathbf{R})$ with $\k =2\pi$ and $a=1.3$, shown for the nine momentum-space points $\mathbf{K}=(U,V)$ with $U\in\{-3.1,0,3.1\}$ and $V\in\{5.4,0,-5.4\}$. The top and bottom galleries correspond to even beam $\mathrm{ePG}(\mathbf{R};1.3)$ and the odd beam $\mathrm{oPG}(\mathbf{R};1.3)$, respectively. Each panel is plotted for $(X,Y)\in[-2,2]^2$.}
  \label{parity-PG}
\end{figure}

In Fig.~\ref{parity-PG} we plot the PG WDF in the transverse plane $(X,Y)$ for representative parameters. 

\subsection{Traveling parabolic-Gauss beams}

We can also find the WDF of the traveling Parabolic–Gauss (TPG) beams, which are defined as the complex superpositions of the even and odd PG families, namely
\begin{equation}
\mathrm{TPG}^{\pm}
=\left(\mathrm{ePG}\pm \ii~\mathrm{oPG}\right)/\sqrt{2}.
\label{TPG}
\end{equation}
Their Fourier coefficients are therefore
\begin{align}
c_{n}^{\mathrm{P}\pm} &=\frac{1}{\sqrt{2}}\left[N_e^{a}c_{n}^{\mathrm{Pe}} \pm \ii ~ N_o^{a} c_{n}^{\mathrm{Po}}\right], \label{TPG c_n} \\ 
N_{e/o}^{a} &= \left[\sum_{n=0}^{\infty}(2-\delta_{n,0})\left|{c}_n^{\mathrm{P(e/o)}}\right|^2I_{n}(\sigma)\right]^{-1/2}.
\end{align}
Note that the product $N_{e/o}^{a}c_n^{\mathrm{P(e/o)}}$ is invariant under multiplying $c_n^{\mathrm{P(e/o)}}$ by any overall prefactor that does not depend on the summation index $n$. Finally, since the TPG wave definition~\eqref{TPG} is already normalized, we obtain the TPG spectral weight 
\begin{equation}
    \mathcal{S}^{\mathrm{TPG\pm}}_{a,\ell} = \left| \sum_{n\in\mathbb{Z}}c_n^{\mathrm{P}\pm}\Q^{n+\ell} I_{n+\ell}(\k \C)\right|^2.
\end{equation}

The TPG Fourier coefficients~\eqref{TPG c_n} satisfy 
\begin{subequations} \label{TPG c symmetries}
\begin{align}
         c_n^{\mathrm{P\pm}}(a)&=\left[c_n^{\mathrm{P}\mp}(-a)\right]^{*}, \\ 
         c_n^{\mathrm{P}\pm}(a) &= c_{-n}^{\mathrm{P}\mp}(a),\\
         c_n^{\mathrm{P}\pm}(a)&=\left[c_{-n}^{\mathrm{P}\pm}(-a)\right]^{*},
\end{align}
\end{subequations}
which leads to the following symmetries in phase space:
\begin{align} 
\mathcal{W}^{\mathrm{TPG}\pm}_{a}(X,Y,U,V)  & = \mathcal{W}^{\mathrm{TPG}\mp}_{-a}(-X,Y,U,-V), \nonumber \\
=\mathcal{W}^{\mathrm{TPG}\mp}_{a}(X,-Y,U,-V) & = \mathcal{W}^{\mathrm{TPG}\pm}_{-a}(-X,-Y,U,V).
\end{align}
Note that, unlike the parity PG case, the TPG WDF symmetries mix different helicities and eigenvalues $a$. Finally, for negative $\k$ we obtain the extended set
\begin{alignat}{2}
  & ~\mathcal{W}^{\mathrm{TPG}\pm}_{a}(X,Y,U,V;\k)      & = \mathcal{W}^{\mathrm{TPG}\mp}_{-a}(-X,Y,U,-V;\k), \notag \\
= & ~\mathcal{W}^{\mathrm{TPG}\mp}_{-a}(X,-Y,-U,V;-\k)  & =\mathcal{W}^{\mathrm{TPG}\mp}_{a}(X,-Y,U,-V;\k), \notag \\
= & ~\mathcal{W}^{\mathrm{TPG}\mp}_{-a}(-X,Y,-U,V;-\k)  & = \mathcal{W}^{\mathrm{TPG}\pm}_{-a}(-X,-Y,U,V;\k), \notag \\
= & ~\mathcal{W}^{\mathrm{TPG}\mp}_{-a}(X,Y,-U,-V;-\k). &
\end{alignat}

\begin{figure}[t]
    \centering
    \includegraphics[width=0.8\linewidth]{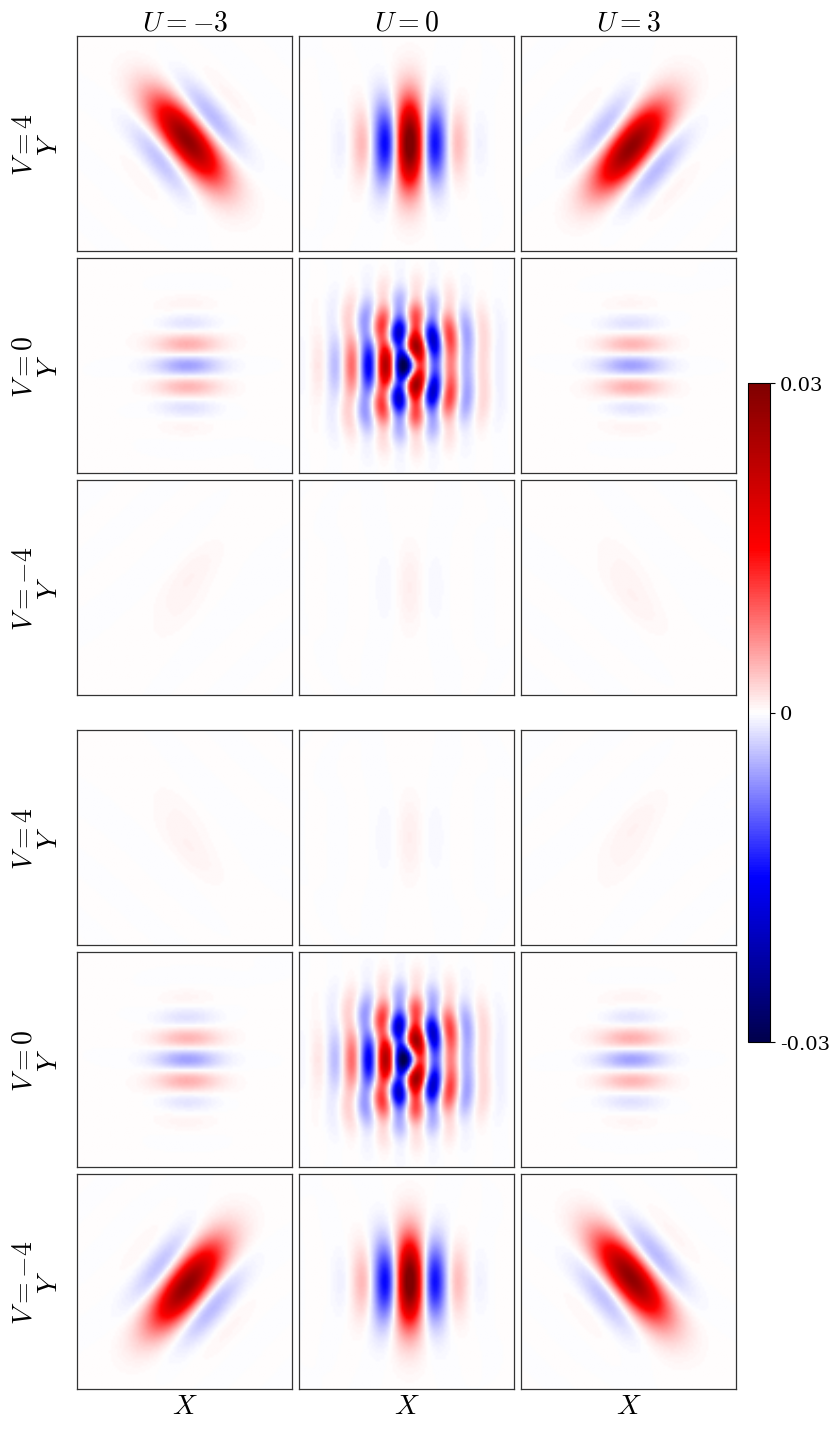} 
    \caption{Wigner distribution function $\mathcal{W}^{\mathrm{TPG}\pm}_a(X,Y)$ of the traveling parabolic–Gauss beam $\mathrm{TPG}(\mathbf{R};a)$ with $\k =5$ and $a=0.25$, shown for the nine momentum-space points $\mathbf{K}=(U,V)$ with $U\in\{-3,0,3\}$ and $V\in\{-4,0,4\}$. The top and bottom galleries correspond to the positive traveling beam $\mathrm{TPG}^+(\mathbf{R};0.25)$ and the negative traveling wave $\mathrm{TPG}^-(\mathbf{R};0.25)$, respectively. Each panel is plotted for $(X,Y)\in[-2,2]^2$.}
  \label{Helical-PG}
\end{figure}

In Fig.~\ref{Helical-PG} we plot the TPG WDF in the transverse plane $(X,Y)$ for representative parameters. 

Finally, just as the MG family, it is easy to prove that the traveling parabolic and parity pair are related in phase space as
\begin{equation}
    \mathcal{W}^{\mathrm{TPG}+}_{a}+\mathcal{W}^{ \mathrm{TPG}-}_{a}=\mathcal{W}^{\mathrm{ePG}}_{a}+\mathcal{W}^{\mathrm{oPG}}_{a}.
\end{equation}

\section{WDF of the cosine–Gauss and sine-Gauss beams}
Cartesian separation of Eq.~\eqref{Hz_Eq_norm} leads to plane-wave solutions of the form
$\Psi(\R;\k)=\exp(\pm\ii\boldsymbol{\k}\cdot\R)$. Two particularly simple HzG waves are obtained by superposing two plane waves with opposite transverse wave vectors $\pm\k\hat{\mathbf y}$. At $z=0$, the cosine–Gauss (CG) and sine-Gauss (SG) waves are
\begin{align}
\mathrm{CG}(\R;\k) &= \sqrt{\frac{\mathrm{e}^{\sigma}}{\pi\cosh\sigma}}\mathrm{e}^{-R^{2}/2}\cos(\k Y),
\label{CG function} \\
\mathrm{SG}(\R;\k) &= \sqrt{\frac{\mathrm{e}^{\sigma}}{\pi\sinh\sigma}}\,\mathrm{e}^{-R^{2}/2}\sin(\k Y),
\label{SG function}
\end{align}
respectively. The spectral functions of the underlying ideal nondiffracting waves $\cos(\k Y)$ and $\sin(\k Y)$ are
\begin{align}
    \psi^{\mathrm{C}}(\phi)&=\pi\left[ \delta(\phi+\pi/2)+\delta(\phi-\pi/2) \right], \label{CG spectral}\\
    \psi^{\mathrm{S}}(\phi)&=-\ii \pi\left[ \delta(\phi+\pi/2)-\delta(\phi-\pi/2) \right]. \label{SG spectral}
\end{align}

\subsection{Cosine–Gauss}
It is straightforward to calculate the CG (or SG) WDF by direct integration using definition~\eqref{WDF_def}. However, we derive it by using the framework developed here.

Expanding the cosine spectral function, Eq.~\eqref{CG spectral}, in a complex Fourier series, we obtain
\begin{equation}
c_{n} = \frac{\ii^n+(-\ii)^n}{2}=
\begin{cases}
0, & n \ \text{odd},\\[4pt]
\ii^{n}, & n \ \text{even},
\end{cases}
\label{CG fourier}
\end{equation}
which produces the CG spectral amplitude
\begin{multline}
\mathcal{A}_{\ell}^{\mathrm{CG}} = \frac{1}{2}\sum_{n\in\mathbb{Z}} \ii^n \Q ^{n+\ell} I_{n+\ell}(\k\C ) \\
+ \frac{1}{2}\sum_{n\in\mathbb{Z}}(-\ii)^{n}\Q^{n+\ell} I_{n+\ell}(\k\C ).
\end{multline}
We now multiply the expression by $1=(\ii)^\ell(-\ii)^\ell$ to obtain
\begin{multline}
\mathcal{A}_{\ell}^{\mathrm{CG}} =(-\ii)^{\ell} \left[  \frac{1}{2}\sum_{n\in\mathbb{Z}}  (\ii \Q) ^{n+\ell} I_{n+\ell}(\k\C )  \right.  \\
\left.  +\frac{(-1)^{\ell}}{2}\sum_{n\in\mathbb{Z}}(-\ii\Q)^{n+\ell} I_{n+\ell}(\k\C ) \right],
\label{A_unsimp}
\end{multline}
which may be evaluated by using the generating function of the modified Bessel functions,
\begin{equation}
\sum_{j\in\mathbb{Z}} t^{j} I_{j}(z) = \exp\!\left[\frac{z}{2}\!\left(t+t^{-1}\right)\right],
\label{Gen_I}
\end{equation}
by reindexing $n+\ell\mapsto n$ in Eq.~\eqref{A_unsimp}. We obtain
\begin{align} 
\mathcal{A}_{\ell}^{\mathrm{CG}} &= (-\ii)^\ell
\begin{cases}
\cos \left(\frac{\k\C }{2}\left[\Q -\Q ^{-1}\right]\right), & \ell \ \text{even},
\\[4pt]
\ii\sin\left(\frac{\k\C }{2} \left[\Q -\Q ^{-1}\right]\right), & \ell \ \text{odd},
\end{cases}
\end{align}
and using the identity $\C (\Q -\Q ^{-1}) = 2(-Y+\ii V)$ [easily proven by using the definition of $\Q$~\eqref{QC_defs}] we have for even $\ell$
\begin{subequations} \label{CG_spectral_amp}
\begin{multline}
    \mathcal{A}_{\ell}^{\mathrm{CG}}=(-\ii)^\ell \\
    \times [\cos\!\left(\k Y\right)\cosh\!\left(\k V\right)+\ii\sin\!\left(\k Y\right)\sinh\!\left(\k V\right)],
\end{multline}
and for odd $\ell$
\begin{multline}
    \mathcal{A}_{\ell}^{\mathrm{CG}}=(-\ii)^\ell \\
    \times [-\cos\!\left(\k Y\right)\sinh\!\left(\k V\right)-\ii\sin\!\left(\k Y\right)\cosh\!\left(\k V\right)].
\end{multline}
\end{subequations}
Using 
\begin{equation} 
| N_{\mathrm{CG}}|^{-2}=\sum_{n=\mathrm{even}} I_n(\sigma)=\cosh\sigma, 
\end{equation}
after some algebra, we get the spectral weight  
\begin{equation}
\mathcal{S}_{\ell}^{\mathrm{CG}}  = \frac{1}{2\cosh\sigma}\left[\cosh(2\k V) + (-1)^{\ell}\cos(2\k Y)\right].
\end{equation}
Inserting this into the general HzG WDF, Eq.~\eqref{General_WDF}, and using equation~\eqref{Gen_I} with $t=1$ to simplify the resulting summations, we obtain
\begin{equation}
    \WF^{\mathrm{CG}}(\GA;\k) = \frac{\WF_{0}(\GA)}{2\cosh\sigma}\left[\mathrm{e}^{-\sigma}\cosh(2\k V)+\mathrm{e}^{\sigma}\cos(2\k Y)\right].
\label{CG WDF}
\end{equation}
This closed expression coincides with the result obtained by direct evaluation of the Wigner integral for the CG wave, and thus provides a nontrivial check of the general HzG formalism developed in this work. 

From Eq.~\eqref{CG WDF} it is clear that $\WF^{\mathrm{CG}}$ is even in each phase-space variable $(X,Y,U,V)$ independently. Moreover, $X$ and $U$ enter only through $\H$, so for fixed $\GA_y=(Y,V)^T$ the dependence on $\GA_x=(X,U)^T$ is purely Gaussian: $\WF^{\mathrm{CG}}\propto e^{-\GA_x^2}$. Consequently, the nontrivial structure is confined to the $\GA_y$ plane. To this end, we rewrite Eq.~\eqref{CG WDF} as
\begin{multline}
\WF^{\mathrm{CG}}(\GA;\k ) = \frac{e^{-\GA_x^{2}}}{2\pi^2(1+e^{-\k ^2})} \left[2e^{-\GA_y^{2}}\cos\left(2\k  Y\right) \right. \\
\left. + e^{-\left[Y^{2}+(V-\k )^{2}\right]} + e^{-\left[Y^{2}+(V+\k )^{2}\right]} \right].
\label{CG-3-Gaussians}
\end{multline}
Here we have simply factored out the common Gaussian envelope in the $(X,U)$–plane and rewritten the $(Y,V)$–dependent modulation. In the $(Y,V)$–plane (for fixed $\GA_{x}$), this form makes it clear that when $\k $ is sufficiently large so that the denominator $1+e^{-\k ^{2}}\approx 1$, the Wigner function is composed of three Gaussian lobes: one centered at $(0,0)$, modulated by $\cos(2\k  Y)$, and two additional positive-definite lobes centered at $(0,\pm\k )$, as illustrated in the left gallery of Fig.~\ref{CGSG-YV}.

\subsection{Sine-Gauss}

\begin{figure}[t]
    \centering
    \includegraphics[width=1.0\linewidth]{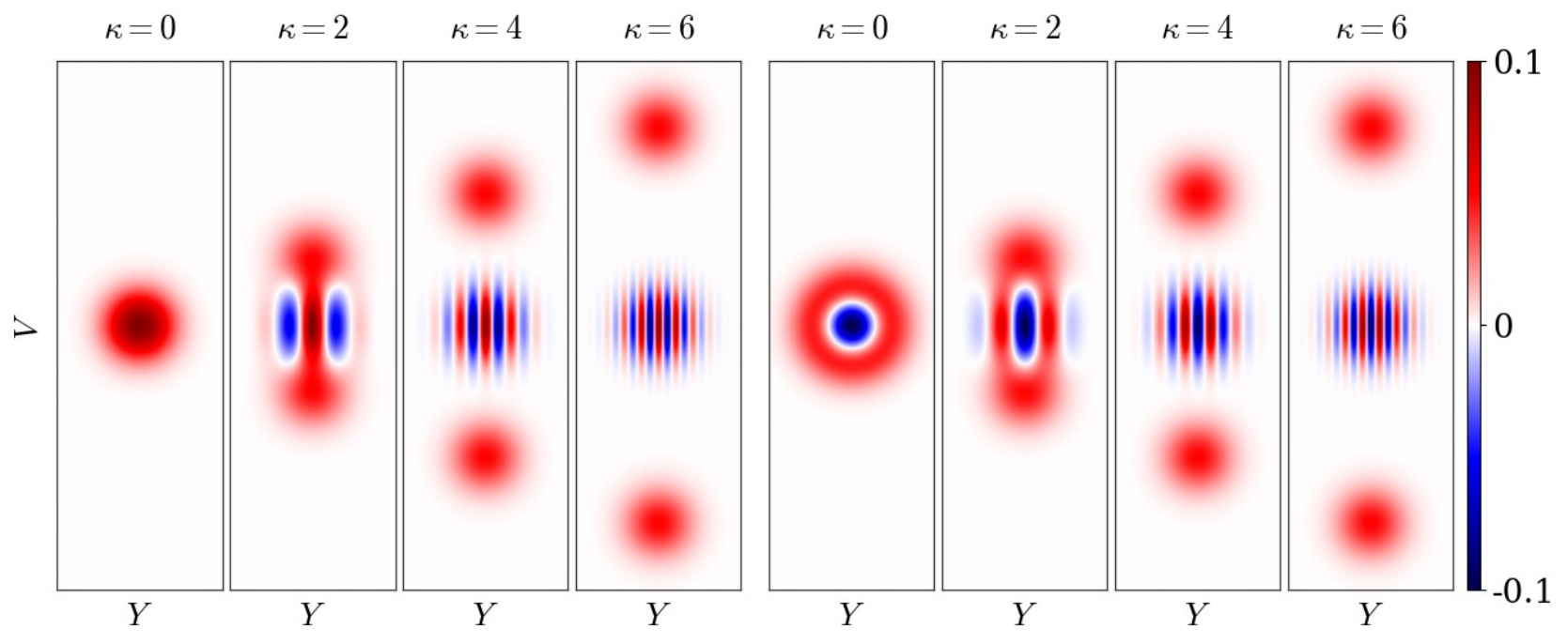} 
  \caption{WDF of the CG beam (left gallery) and the SG beam (right gallery) in the $(Y,V)$-plane for fixed $\GA_{x}=(X,U)=(0,0)$ and four values of the dimensionless transverse wave number, $\k =0,\,2,\,4,\,6$. Each panel shows the phase-space window $-2.5 \le Y \le 2.5$ and $-8 \le V \le 8$.}
  \label{CGSG-YV}
\end{figure}

Using an analysis identical to the CG case, we can derive the WDF of the SG beam as
\begin{equation}
\WF^{\mathrm{SG}}(\GA;\k )=\frac{\WF_{0}(\GA)}{2\sinh\sigma}\left[\mathrm{e}^{-\sigma}\cosh(2\k V)-\mathrm{e}^{\sigma}\cos(2\k Y)\right].
\label{WDF-SG}
\end{equation}
This definition closely resembles Eq.~\eqref{CG WDF}; thus, the conclusions drawn for the CG case also apply here. We may also write the SG WDF as
\begin{multline}
\WF^{\mathrm{SG}}(\GA;\k ) = \frac{e^{-\GA_x^{2}}}{2\pi^2(1-e^{-\k ^2})}\left[-2e^{-\GA_y^{2}}\cos\left(2\k  Y\right) \right.\\
\left. +e^{-\left[Y^{2}+(V-\k )^{2}\right]} + e^{-\left[Y^{2}+(V+\k )^{2}\right]}   \right],
\label{eq:SG-3-Gaussians}
\end{multline}
which, for sufficiently large $\k $, consists of the same two displaced Gaussian lobes as the CG WDF~\eqref{CG-3-Gaussians}, differing only by the sign of the centered oscillatory Gaussian lobe, as illustrated in the right gallery of Fig.~\ref{CGSG-YV}.

Notice that $\WF^{\mathrm{SG}}(\GA;\k )$ is not singular when $\k \to0$ because Eq.~\eqref{SG function} is finite in this limit: using $\sin(\k  Y)\approx \k  Y$ and $\sinh\sigma\approx \sigma=\k ^{2}/2$, one finds
\begin{equation}
\lim_{\k \to 0}\mathrm{SG}(\R;\k )=\sqrt{\frac{2}{\pi}}\mathrm{e}^{-R^{2}/2}Y.
\end{equation}
Accordingly, the WDF has a well-defined limit, namely
\begin{equation}
\lim_{\k \to 0}\WF^{\mathrm{SG}}(\GA;\k )= \WF_{0}(\GA)\left(2\GA_y^2-1\right).
\end{equation}

One can obtain the generalizations of the CG WDF~\eqref{CG WDF} and SG WDF~\eqref{WDF-SG} to an arbitrary transverse wave vector $\boldsymbol{\k}=\k(\cos\phi,\sin\phi)^{T}$ by the replacements $\{\kappa V,\kappa Y\} \mapsto \{\boldsymbol{\k}\cdot\K,\boldsymbol{\k}\cdot\R\}$.

\section{Advantages of the Fourier-coefficient approach}

The analytical method for evaluating the WDF of HzG beams, based on Fourier spectral coefficients, offers significant advantages that deserve a detailed discussion.
Suppose that we want to study a Gaussian-apodized superposition of solutions to the Helmholtz equation~\eqref{Hz_Eq_norm}. Working with two solutions $\Psi_1$ and $\Psi_2$ we are interested in the weighted superposition
\begin{equation}
   \Psi_{\mathrm{sup}} =w_1\Psi_1  + w_2\Psi_2,\qquad w_1,w_2 \in \mathbb{C},
\end{equation}
which is also a solution. The corresponding normalized HzG wave is
\begin{equation}
    U_{\mathrm{sup}} =N_{\mathrm{sup}}\sqrt{\frac{e^\sigma}{\pi}}e^{-R^2/2} \left(w_1\Psi_1  + w_2\Psi_2  \right).
\end{equation}
We now take advantage of the fact that, in our framework, everything is controlled by the Fourier coefficients $c_n$. If we know how to expand the spectral functions of $\Psi_1$ and $\Psi_2$ as complex Fourier series
\begin{equation}
    \psi_1(\phi)=\sum_{n\in\mathbb{Z}} c_n^{(1)} e^{\ii n\phi}, \qquad \psi_2(\phi)=\sum_{n\in\mathbb{Z}} c_n^{(2)} e^{\ii n\phi},
\end{equation}
then the superposition Fourier coefficients are obtained directly:
\begin{equation}
    c_n^{\mathrm{sup}} = w_1c_n^{(1)}+w_2 c_n^{(2)}.
\label{Sup_coef}
\end{equation}
We can now normalize the HzG superposition via Eq.~\eqref{normalization} as
\begin{equation}
    |N_{\mathrm{sup}}|^{-2}=\sum_{n\in\mathbb{Z}} \left| w_1c_n^{(1)}+w_2 c_n^{(2)}\right|^{2} I_n(\sigma).
\label{norm_sup}
\end{equation}
The important point to note is that the Fourier coefficients add linearly, and the same linearity holds for the spectral amplitudes. From Eq.~\eqref{spectral_weights_def} we have
\begin{equation}
\mathcal{A}_{\ell}^{(1,2)} = \sum_{n\in\mathbb{Z}} c_n^{(1,2)}\Q ^{n+\ell}I_{n+\ell}(\k \C ),
\end{equation}
so that, using Eq.~\eqref{Sup_coef},
\begin{equation}
\mathcal{A}_{\ell}^{\mathrm{sup}} =  w_1\mathcal{A}_{\ell}^{(1)}+w_2\mathcal{A}_{\ell}^{(2)}.
\end{equation}
The modulus squared splits into self and interference terms
\begin{multline}
\left|\mathcal{A}_{\ell}^{\mathrm{sup}}\right|^{2} = \left| w_1\right|^{2}\left|\mathcal{A}_{\ell}^{(1)}\right|^{2} + \left| w_2\right|^{2}\left|\mathcal{A}_{\ell}^{(2)}\right|^{2} \\
+2\Re\!\left\{w_1 w_2^{*}\mathcal{A}_{\ell}^{(1)}(\mathcal{A}_{\ell}^{(2)})^{*}\right\}.
\end{multline}
Inserting this into the general HzG Wigner formula~\eqref{General_WDF},
\begin{equation}
    \WF^{\mathrm{sup}}(\GA) = \WF_{0}(\GA)|N_{\mathrm{sup}}|^{2}\sum_{\ell\in\mathbb{Z}}I_{\ell}(-\sigma)\left|\mathcal{A}_{\ell}^{\mathrm{sup}}\right|^{2},
\end{equation}
we obtain
\begin{multline}
    \WF^{\mathrm{sup}}(\GA)= \left|\tfrac{N_{\mathrm{sup}}}{N_1}w_1\right|^{2}\WF^{(1)}(\GA) \\
    + \left|\tfrac{N_{\mathrm{sup}}}{N_2}w_2\right|^{2}\WF^{(2)}(\GA)+ \WF^{\mathrm{int}}_{1,2}(\GA),
\label{Sup_WDF}
\end{multline}
where the interference contribution is
\begin{multline}
    \WF^{\mathrm{int}}_{1,2}(\GA)= 2|N_{\mathrm{sup}}|^2\WF_{0}(\GA) \\
    \times \sum_{\ell\in\mathbb{Z}} I_{\ell}(-\sigma)\Re\!\left\{w_1\mathcal{A}_{\ell}^{(1)}\left(w_2\mathcal{A}_{\ell}^{(2)}\right)^{*}\right\}.
\end{multline}
Therefore, we directly have the total WDF as a weighted sum of the individual WDFs plus an interference term built from the cross term $\mathcal{A}_{\ell}^{(1)}(\mathcal{A}_{\ell}^{(2)})^{*}$ obtained purely from the set $\{c_n^{(1)},c_n^{(2)}\}$ without computing any additional Weyl transform~\cite{Case2008}. The extension to superpositions of more than two HzG waves is completely straightforward. For an un-normalized superposition of $N$ arbitrary solutions to the 2D Helmholtz equation 
\begin{equation}
    \Psi(\R;\k)=\sum_{i=1}^{N}w_i\Psi^{(i)}(\R;\k),\qquad w_i \in \mathbb{C},
\end{equation}
we have
\begin{equation}
    \WF^{\mathrm{sup}}(\GA)=|N_{\mathrm{sup}}|^2 \sum_{i=1}^{N}\left|\frac{w_i}{N_i}\right|^{2}\WF^{(i)}(\GA)+\frac{1}{2}\sum_{i\neq j}\WF^{\mathrm{int}}_{i,j}(\GA),
\end{equation}
where 
\begin{equation}
    |N_{\mathrm{sup}}|^{-2}=\sum_{n\in\mathbb{Z}} \left|\sum_{i=1}^N w_ic_n^{(i)}\right|^{2} I_n(\sigma),
\end{equation}
and
\begin{multline}
    \WF^{\mathrm{int}}_{i,j}(\GA)= 2|N_{\mathrm{sup}}|^2\WF_{0}(\GA) \\
    \times \sum_{\ell\in\mathbb{Z}} I_{\ell}(-\sigma)\Re\!\left\{w_i\mathcal{A}_{\ell}^{(i)}\left(w_j\mathcal{A}_{\ell}^{(j)}\right)^{*}\right\}.
\end{multline}

\subsection{Example}
We illustrate how to apply our framework with an un-normalized superposition of ideal nondiffracting solutions of the Helmholtz equation $ \left(\nabla_{\perp}^2+\kappa^2\right)\Psi_m(\R;\k)=0$, namely
\begin{gather}
    \Psi_m(\R;\k) = w_1\cos(\k Y)+w_2\,J_m(\k R)\sin(m\theta),
\end{gather}
where $w_1$ and $w_2$ are arbitrary complex numbers and $J_m(\k R)\sin(m\theta)$ is an odd-parity Bessel wave with $m=\pm1,\pm2,\dots$. The associated spectral function is
\begin{equation}
    \psi_m^\Psi(\phi)= w_1\pi\left[\delta\left(\phi+\frac{\pi}{2}\right)+\delta\left(\phi-\frac{\pi}{2}\right)\right]+w_2\ii^{-m}\sin(m\phi),
\end{equation}
which yields the complex Fourier coefficients
\begin{equation}
    c^\Psi_{n,m}= w_1\frac{\ii^n+(-\ii)^n}{2}+\frac{w_2}{2\ii^{m+1}}\left(\delta_{n,m}-\delta_{n,-m}\right).
\end{equation}
Applying the normalization scheme in Eq.~\eqref{norm_sup}, we see that the cross term in $|c^\Psi_{n,m}|^2$ vanishes when included in the normalization sum. Hence, we obtain the normalized HzG wave
\begin{multline}
    U_m^\Psi(\R) = \sqrt{\frac{e^\sigma/\pi}{|w_1|^2\cosh\sigma+\frac{1}{2}|w_2|^2I_m(\sigma)}} \\
    \times e^{-R^2/2}\left[ w_1\cos(\k Y)+w_2J_m(\k R)\sin(m\theta)\right].
\end{multline}

Following the prescription of Eq.~\eqref{Sup_WDF} we readily write
\begin{multline}
    \WF^{\Psi}_m(\GA) = \frac{2|w_1|^2\cosh(\sigma)\WF^{\mathrm{CG}}(\GA) }{2|w_1|^2\cosh\sigma+|w_2|^2I_m(\sigma)} \\[2pt]
    +\frac{|w_2|^2I_m(\sigma)\WF^{\mathrm{oBG}}_m(\GA)}{{2|w_1|^2\cosh\sigma+|w_2|^2I_m(\sigma)}}+\WF^{\mathrm{int}}_m(\GA),
\label{WDF_Sup_Example}
\end{multline}
where the CG WDF $\WF^{\mathrm{CG}}(\GA)$ is given by Eq.~\eqref{CG WDF} and $\WF^{\mathrm{oBG}}_m(\GA)$ corresponds to the WDF of the odd BG wave
\begin{equation}
    \mathrm{oBG}_m(\R;\k)=\sqrt{\frac{2e^\sigma}{\pi I_m(\sigma)}}e^{-R^2/2}J_m(\k R)\sin(m\theta),
\end{equation}
and is easily expressible as the single sum  
\begin{multline}
\WF^{\mathrm{oBG}}_m(\GA) = \frac{\WF_0(\GA)}{2\,I_m(\sigma)} \sum_{\ell\in\mathbb{Z}} \left(-\sqrt{ \frac{\H+\J}{\H-\J} }\right)^{\ell}I_\ell(\sigma) \\
\times \left|Q^{m}I_{\ell+m}\!\left(\kappa C\right)-Q^{-m}I_{\ell-m}\!\left(\kappa C\right)\right|^{2}
\label{odd BG WDF}
\end{multline}
after using the odd BG amplitude
\begin{equation}
\mathcal{A}_{\ell,m}^{\mathrm{oBG}} =\frac{Q^{\ell}}{2\ii^{m+1}}\left[Q^{m}I_{\ell+m}\!\left(\kappa C\right)-Q^{-m}I_{\ell-m}\!\left(\kappa C\right)\right].
\end{equation}
Notice that in Eq.~\eqref{odd BG WDF} we took out the factor of $Q^\ell$ within the absolute value and used the polar form of $Q$~\eqref{polar Q} to write $|Q|^2$ in terms of the square root involving the Hamiltonian $\H$ and angular momentum $\J$. We also included the $(-1)^\ell$ from $I_\ell(-\sigma)=(-1)^\ell I_\ell(\sigma)$ into the parentheses with the square root factor. Finally, the interference term reads
\begin{multline}
\WF^{\mathrm{int}}_{m}(\GA) =\frac{4\WF_{0}(\GA) }{2|w_1|^2\cosh\sigma+|w_2|^2I_m(\sigma)} \\
\times \sum_{\ell\in\mathbb{Z}} I_{\ell}(-\sigma)\, \Re\!\left\{w_1\mathcal{A}_{\ell}^{\mathrm{CG}}\,\left(w_2 \mathcal{A}_{\ell,m}^{\mathrm{oBG}}\right)^{*}\right\},
\label{interference_example}
\end{multline}
with the CG amplitude $\mathcal{A}_{\ell}^{\mathrm{CG}}$ given by Eq.~\eqref{CG_spectral_amp}.

\begin{figure}[t]
    \centering
    \includegraphics[width=0.9\linewidth]{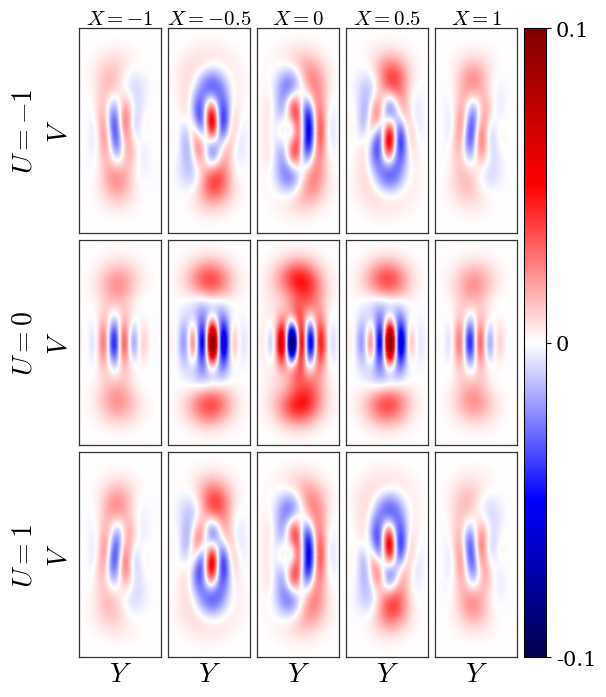}
  \caption{WDF of the oBG and CG superposition in Eq.~\eqref{WDF_Sup_Example}. Data: $\kappa=3$ and $m=3$, and complex weights $w_1=0.6+0.3\,\mathrm{i}$ (CG) and $w_2=2.34+1.17\,\mathrm{i}$ (oBG), evaluated on the $Y$-$V$ plane for the momentum-space samples $U\in\{-1,0,1\}$ and the position samples $X\in\{-1,-0.5,0,0.5,1\}$. The vertical axis is $V\in[-5,5]$ and the horizontal axis is $Y\in[-2,2]$.}
\label{example}
\end{figure}

In Fig.~\ref{example}, we plot the WDF of the example superposition~\eqref{WDF_Sup_Example} for representative parameter values.

\begin{figure}[t]
    \centering
    \includegraphics[width=0.8\linewidth]{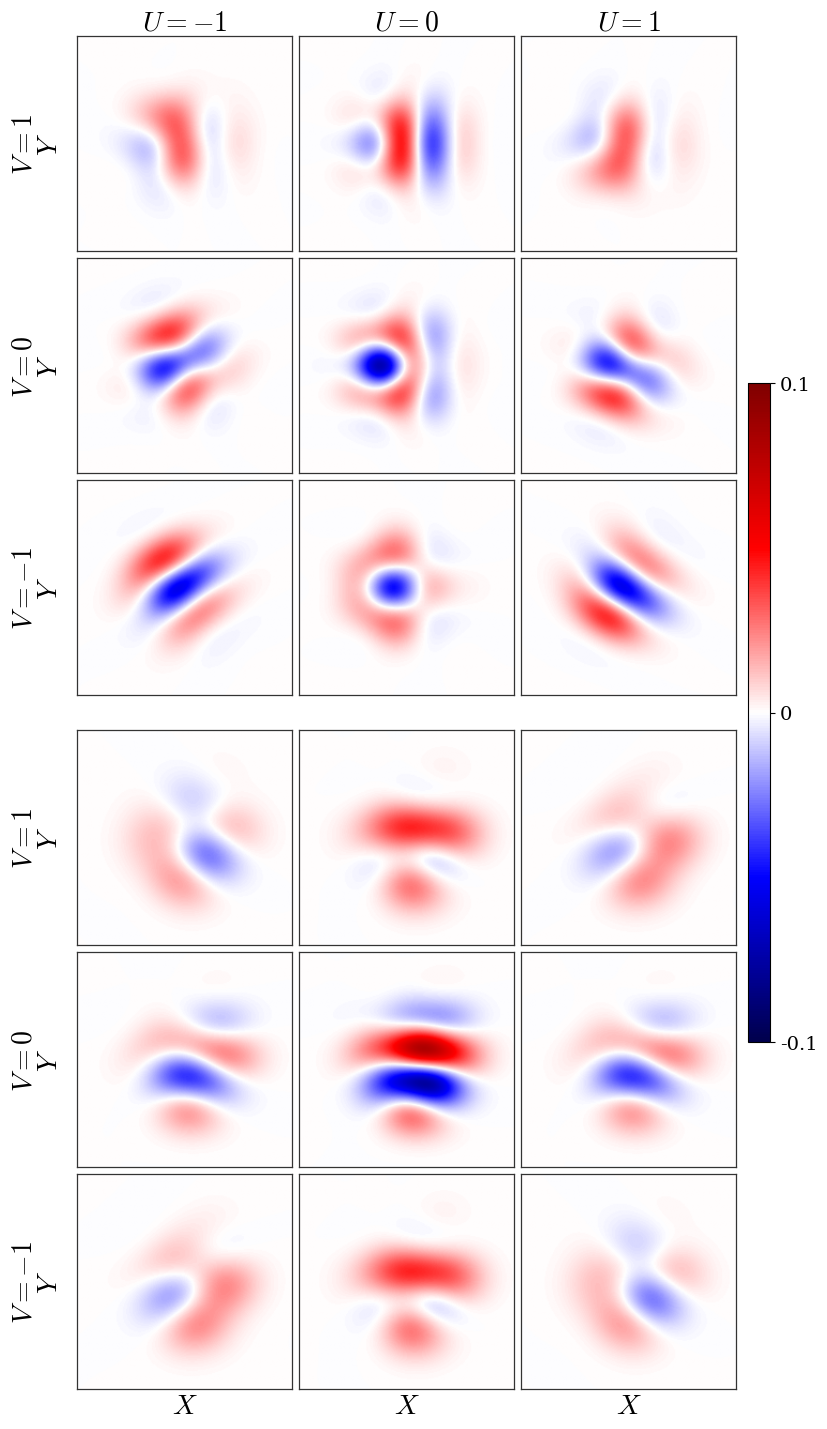} 
  \caption{Wigner distribution function $\mathcal{W}^{U}(X,Y)$ of the Gaussian-apodized superpositions $\Psi^{(a)}$ and $\Psi^{(b)}$, shown for the nine momentum-space points $\mathbf{K}=(U,V)$ with $U\in\{-1,0,1\}$ and $V\in\{1,0,-1\}$. Top gallery corresponds to WDF of $\sqrt{e^\sigma/\pi}N^{(a)}e^{-R^2/2}\Psi^{(a)}$ (with $\kappa=2$), and bottom gallery to $\sqrt{e^\sigma/\pi}N^{(b)}e^{-R^2/2}\Psi^{(b)}$ (with $\kappa=1.5$). Each panel is shown for $(X,Y)\in[-2.5,2.5]^2$.}
  \label{numerical example}
\end{figure}

On the other hand, in Fig~\ref{numerical example}, we plot two galleries for the HzG WDF associated with the following ideal Helmholtz superpositions
\begin{align}
\Psi^{(a)}
&=
\left[\Psi^{\mathrm{eB}}_{2} +\Psi^{\mathrm{eM}}_{2}\right] +\ii \left[\Psi^{\mathrm{oP}}_{2}+\Psi^{\mathrm{S}}\right], \quad \epsilon=2.1,
\end{align}
\begin{multline}
\Psi^{(b)} =
\Psi^{\mathrm{eB}}_{3}
-\Psi^{\mathrm{oB}}_{-3}
+\Psi^{\mathrm{eM}}_{2}
-\Psi^{\mathrm{oM}}_{2} \\
+\Psi^{\mathrm{eP}}_{2.3}
-\Psi^{\mathrm{oP}}_{-2.3}
+\Psi^{\mathrm{C}}
-\Psi^{\mathrm{S}},
\qquad \epsilon=3.0.
\end{multline}
where we use the notation from Table~\ref{tab:ideal-families}.

\section{WDF of the HzG in terms of Laguerre-Gauss functions}

Plane waves are the standard basis for expanding nondiffracting and HzG beams. To calculate the WDF, we expanded the HzG beam in terms of BG beams, namely [cf. Eq.~\eqref{BG expansion}]
\begin{align}
    U(\R;\k) &= \frac{1}{\sqrt D} \sum_{m\in\mathbb{Z}} c_{m}\,\ii^{m}\sqrt{I_{m}(\sigma)} \,\BG_{m}(\R;\k), \label{HzG_BG_expansion_recalled} \\
    D &= \sum_{m\in\mathbb{Z}}|c_{m}|^{2} I_{m}(\sigma),
\end{align}
where we have fixed the normalization phase to unity without loss of generality, and the normalized BG field of order $m$ is [cf. Eq.~\eqref{BG_def}]
\begin{equation}
\BG_{m}(\R;\k) = \sqrt{\frac{e^{\sigma}}{\pi I_{m}(\sigma)}}\,e^{-R^{2}/2}J_{m}(\k R)\,e^{\ii m\theta}.
\end{equation}

However, we note that the BG beams can also be expressed in terms of helical Laguerre-Gauss (LG) modes. These LG modes provide an orthonormal basis in circular coordinates for the paraxial wave equation. In this section, we derive the expansion of HzG beams in LG modes and use it to compute their WDF as a series of products of LG functions. 

Normalized LG modes with radial index $n=0,1,2,\ldots$ and azimuthal index $m\in\mathbb{Z}$ are defined as
\begin{multline}
\LG_{n}^{m}(\R)=(-1)^{n}\sqrt{\frac{n!}{\pi\,(n+|m|)!}} \\
\times R^{|m|}L_{n}^{|m|}(R^{2})\,e^{-R^{2}/2}e^{\ii m\theta},
\label{LG_def_recalled}
\end{multline}
where $L_{n}^{|m|}(z)$ is the associated Laguerre polynomial. 

The expansion of the BG beams in terms of LG beams was derived in Ref.~\cite{Dominguez-Cruz2025}, we have
\begin{equation}
    \BG_m(\R,\k ) = \sum_{n=0}^{\infty} \frac{u_{nm}}{\sqrt{I_m(\sigma)}} \LG_n^m(\R),
    \label{BGLG}
\end{equation}
with
\begin{equation}
     u_{nm}=\frac{(-1)^{n+(|m|/2)-m/2}~(\k /2)^{2n+|m|}}{\sqrt{n!(n+|m|)!}}.
\end{equation}

Inserting this expression into Eq.~\eqref{HzG_BG_expansion_recalled}, we obtain the LG expansion of an arbitrary HzG wave,
\begin{equation}
U(\R;\k) = \frac{1}{\sqrt D}\sum_{n=0}^{\infty}\sum_{m\in\mathbb{Z}} c_{m}\ii^{m}u_{nm}\LG_n^m(\R).
\label{HzG_LG_expansion}
\end{equation}
This result is also conceptually important: it shows that the Fourier coefficients completely determine the decomposition of any HzG wave into the circular eigenfunctions of the paraxial wave equation. In this sense, Eq.~\eqref{HzG_LG_expansion} provides an explicit bridge between the HzG families and the standard eigenmode bases of the paraxial wave equation, and it immediately enables re-expansions into other separable eigenbases (Hermite-Gauss or Ince-Gauss) by composing with the corresponding mode-overlap relations.

We now insert \eqref{HzG_LG_expansion} into the WDF definition \eqref{WDF_def}. To compute the resulting integral, we clearly require the \textit{Weyl transform} \cite{Case2008}
\begin{multline}
\WE_{n',m'}^{n,m}(\GA)
\equiv
\int_{\mathbb{R}^2} \frac{\dd^{2}\q}{(2\pi)^{2}}\,e^{-\ii\K\cdot\q}\, \\
\times \LG_{n'}^{m'}\!\left(\R-\frac{\q}{2}\right)^{*}
\LG_{n}^{m}\!\left(\R+\frac{\q}{2}\right),
\label{Weyl_LG_def_recalled}
\end{multline}
of two LG modes. 
Remarkably, as shown in Ref.~\cite{P129}, this integral admits a closed form evaluation in terms of the product of LG functions:
\begin{equation}
\WE_{n',m'}^{n,m}(\GA)
=
\frac{\ii^{\mu'-\mu+a-a'}}{\pi}\,
\LG_{a_{<}}^{\,a'-a}(\A)\,
\LG_{b_{<}}^{\,b'-b}(\B),
\end{equation}
where $\mu = 2n+|m|$, ~$\mu' = 2n'+|m'|$,  the vector arguments are
\begin{subequations}
    \begin{align}
\A &\equiv (X+V,\,U-Y)^{\mathsf T}, \\
\B &\equiv (Y+U,\,V-X)^{\mathsf T},
\end{align}
\end{subequations}
and the indices $a$ and $b$ read
\begin{align}
a &=n+\frac{|m|}{2}+\frac{m}{2},\quad b=n+\frac{|m|}{2}-\frac{m}{2}, 
\label{a_and_b}
\end{align}
with the primed counterparts $a',b'$ obtained by replacing $(n,m)\mapsto(n',m')$, and
\begin{equation}
    a_{<} \equiv \min(a,a'),\quad b_{<}\equiv \min(b,b').
\end{equation}

Putting it all together, we get 
\begin{equation}
\WF^{U}(\GA)
=
\frac{1}{D}
\sum_{n,n'\geq 0} \sum_{m,m'\in\mathbb{Z}}c_{m'}^{*}c_{m}\ii^{m-m'}u_{n'm'}u_{nm}
\WE_{n',m'}^{n,m}.
\label{HzG_WDF_4sum_explicit}
\end{equation}
We can also re-index the sum in terms of $a,b,a',b'$ by using $m=a-b$, $n=\min(a,b)$ (and writing $n+|m|=\max(a,b)$). This converts $\sum_{n\ge0}\sum_{m\in\mathbb Z}$ into $\sum_{a\ge0}\sum_{b\ge0}$. We finally obtain 
\begin{multline}
\WF^{U}(\GA)= \frac{1}{\pi D} \sum_{a,b,a',b'\geq 0} c_{a-b}c_{a'-b'}^{*} \\
\times \frac{\ii^{a-a'}\left(\k/2\right)^{a+b+a'+b'}}{\sqrt{a!b!a'!b'!}}
\LG_{a_{<}}^{a'-a}(\A)\LG_{b_{<}}^{b'-b}(\B).
\label{HzG_WDF_ab_simplified}
\end{multline}

Equations~\eqref{HzG_WDF_4sum_explicit} and~\eqref{HzG_WDF_ab_simplified} also yield the WDF of an arbitrary HzG wave once the Fourier coefficients $c_n$ are known. Although these expressions are computationally more demanding than~\eqref{General_WDF} due to the fourfold summations, they provide a nontrivial expansion of $\WF$ in terms of the circular Laguerre-Gauss eigenfunctions of the paraxial wave equation. 

\section{Propagation through paraxial ABCD systems}\label{SectABCD}

HzG beams can be propagated through paraxial media by applying the linear ABCD transformations to their relevant beam parameters, see Ref.~\cite{P36}. Similarly, the WDF of the HzG beams can be propagated through the ABCD system. Consider that the $4 \times 4$ symplectic \cite{alonso2011wigner,Bastiaans1979} 
\begin{equation}
  \mathbb{T} =
  \begin{bmatrix}
  \mathbb{A} & \mathbb{B}\\
  \mathbb{C} & \mathbb{D}
  \end{bmatrix}, \quad
  \mathbb{T}^{-1} =
  \begin{bmatrix}
  \mathbb{D} & -\mathbb{B}\\
  -\mathbb{C} & \mathbb{A}
  \end{bmatrix},
  \quad
  \det \mathbb{T}=1.
  \label{ABCD}
\end{equation}
represents the paraxial system, where $\mathbb{A}$, $\mathbb{B}$, $\mathbb{C}$, and $\mathbb{D}$ are $2 \times 2$ matrices.

Let $\WF^{U}(\GA; z_1)$ denote the WDF at the input plane $z=z_1$ of an ABCD system, then the WDF at the output plane $z=z_2$ is given by
\begin{align}
    \WF^{U}(\GA; z_2) &= \WF^{U}(\mathbb{T}^{-1} \GA; z_1).
\end{align}
From Eq.~\eqref{ABCD}, we have
\begin{align}
    \WF^{U}\!\left( \mathbf{R},\mathbf{K};z_{2}\right)  &= \WF^{U}\!\left(\mathbb{D}\mathbf{R}-\mathbb{B}\mathbf{K},-\mathbb{C}\mathbf{R}+\mathbb{A}
\mathbf{K};z_{1}\right).
\end{align}

For example, consider a standard $2f$ optical system where the field at the object plane is described by the coherent cosine-Gauss beam Eq.~\eqref{CG function}. Its WDF Eq.~\eqref{CG-3-Gaussians} exhibits a structured phase-space profile consisting of Gaussian envelopes modulated by oscillatory interference terms. In particular, the cosine modulation in the spatial domain gives rise to a splitting of the WDF into multiple lobes in $\mathbf{K}$ space, together with cross terms that encode phase correlations.

The optical paraxial system consists of an air space of length $f$, followed by a lens with a focal length $f$, and another air space of length $f$. The ABCD matrix of the system reads
\begin{equation}
\mathbb{T} =
\left[
\begin{array}{cc|cc}
0 & 0 & F & 0 \\
0 & 0 & 0 & F \\
\hline
-1/F & 0 & 0 & 0 \\
0 & -1/F & 0 & 0
\end{array}
\right].
\end{equation}
where $F=f/z_R$ is the dimensionless focal distance and $z_R = k w_0^2 / 2$ is the Rayleigh distance. Consequently, the WDF of the CG beams follows from the transformation $(\R,\K)\mapsto(-F\K,\R/F)$. From Eq.~\eqref{CG-3-Gaussians}, we get
\begin{multline}
\WF_{\mathrm{out}}^{\mathrm{CG}}(\GA;\k)= \frac{ \exp\!\left(-F^{2}K^{2}-\frac{R^{2}}{F^{2}}\right) } {2\pi^{2}\cosh\sigma} \\ \times \left[
\mathrm{e}^{-\sigma} \cosh\!\left(\frac{2\k Y}{F}\right) + \mathrm{e}^{\sigma} \cos\!\left(2\k F V\right) \right].
\end{multline}

We can now use this WDF to recover features of the CG beam at the output plane. Finding the marginals of the WDF, Eq.~\eqref{marginals}, we get: 
\begin{itemize}
    \item The output intensity is
\begin{align}
I_{\mathrm{out}}^{\mathrm{CG}}(\R) &\equiv \int_{\mathbb{R}^{2}}\dd^{2}\K\,\WF_{\mathrm{out}}^{\mathrm{CG}}(\R,\K;\k), \nonumber \\
&=\frac{\mathrm{e}^{-\sigma}\exp\!\left(-R^{2}/F^{2}\right)}{\pi F^{2} \cosh\sigma} \cosh^{2}\!\left(\frac{\k Y}{F}\right).
\end{align}
\item The output power spectrum is
\begin{align}
\widetilde I_{\mathrm{out}}^{\mathrm{CG}}(\K) &\equiv \int_{\mathbb{R}^{2}}\dd^{2}\R\, \WF_{\mathrm{out}}^{\mathrm{CG}}(\R,\K;\k), \nonumber \\
&= \frac{ F^{2}\mathrm{e}^{\sigma} \exp\!\left(-F^{2}K^{2}\right) } {\pi\cosh\sigma} \cos^{2}\!\left(\k F V\right).
\end{align}
\end{itemize}
This example shows how the WDF formalism provides a compact route from the input beam to measurable quantities after propagation through a first-order optical system without the need to evaluate additional diffraction integrals.

In the case of a partially coherent CG beam, the mutual coherence function can be modeled as a superposition or ensemble average of coherent realizations, leading to a WDF of the form $\langle\WF^{\mathrm{CG}}(\GA;\k;\xi)\rangle _{\xi}$, where $\xi$ denotes a set of random parameters describing the statistical fluctuations, e.g., phase, amplitude, or displacement \cite{Bastiaans1986}. As a consequence, the interference structures present in the coherent WDF are progressively smoothed as the degree of coherence decreases. In phase space, this corresponds to a broadening and attenuation of the oscillatory cross terms, while the main Gaussian lobes remain robust. 

Under propagation through an ABCD system, each phase-space component evolves according to the same linear canonical transformation. Therefore, the partially coherent WDF of an HzG beam at any plane $z$ can be obtained directly from the coherent results derived in previous sections by applying the mapping $(\R,\K) \mapsto (\mathbb{A}\R + \mathbb{B}\K, \mathbb{C}\R + \mathbb{D}\K)$, followed, if necessary, by ensemble averaging. This procedure avoids the need to explicitly propagate the mutual coherence function, which is generally more cumbersome because it depends on two spatial variables. The physical interpretation of this result is transparent: the propagation of partially coherent HzG beams can be understood as a transport of a phase-space distribution whose structure encodes both intensity and coherence properties. As a result, the evolution of beam quality, divergence, and coherence can be analyzed in a unified manner.

\section{Conclusions}

In this work, we developed a unified phase–space theory for HzG beams by deriving a general analytical expression for their WDF in terms of the complex Fourier coefficients of their angular spectrum. This result provides a compact, rapidly convergent series representation that applies to arbitrary HzG wavefields, regardless of the coordinate system or symmetry class. As a direct consequence, we obtained a universal normalization scheme valid for any HzG beam, expressed as a simple series involving modified Bessel functions, which constitutes one of the analytical contributions of this work.

The presented formalism enabled the explicit determination of the WDF of the Mathieu–Gauss, parabolic–Gauss, cosine–Gauss, and sine–Gauss beams, thereby completing the phase-space characterization of the four fundamental HzG families. Beyond explicit formulas, the theory shows that the HzG WDF can be expressed in terms of quadratic phase-space forms, which provide different sets of independent variables and reveal underlying algebraic structures. Under suitable conditions, this structure allows the WDF to be mapped onto a Poincaré-sphere associated with an SU(2) algebra, providing a geometric interpretation in which beam symmetries correspond to well-defined rotations and reflections in phase space.

Furthermore, the Fourier-coefficient approach provides a systematic framework for analyzing parity, conjugation, and rotational symmetries directly at the Wigner function level, thereby uncovering invariance properties that are not evident in coordinate-space descriptions. An additional noteworthy result is that the general HzG WDF can be expressed as a weighted sum of Laguerre–Gauss functions, establishing a direct link between nondiffracting Helmholtz solutions and paraxial eigenmodes. Altogether, the theory generalizes and unifies previous results, providing a versatile analytical tool for the study and engineering of structured optical fields in phase space, with potential applications in beam design, coherence analysis, and optical information processing.

The present results show that the phase-space structure of HzG beams is governed by a set of physically meaningful variables, providing a compact description that is directly linked to measurable quantities such as intensity and angular spectra. This opens the possibility of using the present framework as a tool for beam characterization, ray-tracing models, and modal analysis in structured-light systems \cite{Bastiaans1979}.

\section*{Data availability}

The data that support the findings of this article are not publicly available upon publication because it is not technically feasible and/or the cost of preparing, depositing, and hosting the data would be prohibitive within the terms of this research project. The data are available from the authors upon reasonable request.

\medskip
\appendix

\section{Derivation of the WDF of the HzG beams} 
\label{Appendix A}

We begin by inserting the plane–wave representation of the HzG field,
Eq.~\eqref{HzG_wave},
\begin{equation}
U(\R)
= N \sqrt{\frac{e^\sigma}{\pi}} \mathrm{e}^{-R^{2}/2}
  \int_{-\pi}^{\pi} \frac{\dd\phi}{2\pi}
  \psi(\phi)e^{\ii \R \cdot \boldsymbol{\k}},
\end{equation}
with $\boldsymbol{\k}=\k(\cos\phi,\sin\phi)^{\mathsf T}$ into the Wigner function definition, Eq.~\eqref{WDF_def},
$$
\WF^{U}(\GA)
=\int_{\mathbb{R}^2} \frac{\dd^{2}\q}{(2\pi)^{2}} \mathrm{e}^{-\ii\K\cdot\q} U^{*}\!\left(\R-\frac{\q}{2}\right) U\!\left(\R+\frac{\q}{2}\right).
$$
\paragraph{Integral setup.} A direct calculation gives the shifted fields
\begin{multline}
U(\R+\q/2) = N\sqrt{\frac{e^\sigma}{\pi}} \exp\left(-\frac{R^{2}}{2}-\frac{\R\cdot\q}{2}\right) \\
\times \int_{-\pi}^{\pi} \frac{\dd\phi}{2\pi} e^{-\frac{1}{8}{\bf q}^{2}+\frac{\ii }{2} \boldsymbol{\k}\cdot {\bf q}}  e^{\ii\boldsymbol{\k} \cdot \R}\psi(\phi), \label{R+q_app}
\end{multline}
\begin{multline}
U^{*}(\R-\q/2) = N^{*}\sqrt{\frac{e^\sigma}{\pi}} \exp\left(-\frac{R^{2}}{2}+\frac{\R\cdot\q}{2}\right) \\
\times \int_{-\pi}^{\pi} \frac{\dd\phi'}{2\pi} e^{-\frac{1}{8}{\bf q}^{2} +\frac{\ii }{2}\boldsymbol{\k}' \cdot {\bf q}} e^{-\ii\boldsymbol{\k}' \cdot \R }\psi^{*}(\phi'), \label{R-q_app}
\end{multline}
where $\boldsymbol{\k}'=\k(\cos\phi',\sin\phi')^{\mathsf T}$. Multiplying Eqs.~\eqref{R+q_app} and \eqref{R-q_app} and including the factor
$\mathrm{e}^{-\ii\K\cdot\q}$, we obtain the integrand $I=\mathrm{e}^{-\ii\K\cdot\q} U^{*}\!\left(\R-\frac{\q}{2}\right) U\!\left(\R+\frac{\q}{2}\right)$
\begin{multline}
I=|N|^{2}\frac{e^{\sigma}}{\pi}\,e^{-R^{2}}
\iint_{-\pi}^{\pi}\frac{\dd\phi\,\dd\phi'}{4\pi^{2}}\; \\
\times \left[e^{-\frac{1}{4}{\bf q}^{2} +\ii\left(\frac{1}{2}\boldsymbol{\Delta\k}_{+}-\K\right)\cdot {\bf q}}\right]e^{\ii\R\cdot\boldsymbol{\Delta\k}_{-}}
\psi^{*}(\phi')\psi(\phi),
\label{integrand_app}
\end{multline}
with $\boldsymbol{\Delta\k}_{\pm}\equiv \boldsymbol{\k} \pm \boldsymbol{\k}'$. To obtain the WDF, we integrate the term in brackets with respect to the measure $\dd^2 {\bf q}$ over all space by using the identity
\begin{equation}
    \int_{\mathbb{R}^2}\exp\left(-\frac{1}{4}{\bf q}^2+\ii {\bf a}\cdot {\bf q} \right)\dd^2{\bf q} = 4\pi e^{-{\bf a}^2},
\end{equation}
with ${\bf a}=\frac{1}{2}\boldsymbol{\Delta\k}_{+}-\K$. We readily obtain
\begin{widetext}
\begin{multline}
\WF^{U}(\GA) = |N|^{2}\WF_{0}(\GA) {\iint}_{-\pi}^{\pi}\frac{\dd\phi\dd\phi'}{4\pi^{2}} \psi(\phi)\psi^{*}(\phi') e^{-\sigma\cos(\phi-\phi')} 
\exp\left\{\k\left([U+\ii X]\cos \phi +[V+\ii Y]\sin\phi\right) \right\} \\ \times  
\exp\left\{ \k\left([U+\ii X]^{*}\cos \phi'+[V+\ii Y]^{*}\sin \phi'\right) \right\},
\label{W_double_phi_nice_app}
\end{multline}
with $\sigma=\k^{2}/2$ and $\WF_{0}(\GA)$ given by Eq.~\eqref{W0}.
\end{widetext}

\paragraph{Reducing the angular dependence.}
In Eq.~\eqref{W_double_phi_nice_app} the nontrivial $\phi$–dependence enters through the combination $(U+\ii X)\cos\phi+(V+\ii Y)\sin\phi$ (and its complex conjugate for $\phi'$). Define
\begin{equation}
A\equiv U+\ii X,\qquad B\equiv V+\ii Y,
\end{equation}
so the linear form is $A\cos\phi+B\sin\phi$. Using the standard definitions of sine and cosine in terms of complex exponentials, one finds
\begin{equation}
A\cos\phi+B\sin\phi
=\frac{1}{2}\left[(A-\ii B)e^{\ii\phi}+(A+\ii B)e^{-\ii\phi}\right].
\end{equation}
Introduce the phase–space combinations
\begin{equation}
Z\equiv A^{2}+B^{2}=\L+\ii\D, \qquad W\equiv A+\ii B,
\end{equation}
[where $\L$ and $\D$ are given by \eqref{Lagrangian} and \eqref{Dot product}] so that $Z=W(A-\ii B)$ and hence, for $W\neq 0$,
\begin{equation}
A\cos\phi+B\sin\phi
=\frac{1}{2}\left[W e^{-\ii\phi}+\frac{Z}{W}e^{\ii\phi}\right].
\label{ZW}
\end{equation}
For $Z\neq 0$ define the principal square root and its associated ratio
\begin{align}
\C &\equiv \sqrt{Z}=\sqrt{\L+\ii\D}, \\
\Q &\equiv \frac{W}{\C}=\frac{(U-Y)+\ii(X+V)}{\C},
\label{C and Q}
\end{align}
which gives the identity
\begin{equation}
A\cos\phi+B\sin\phi
=\frac{\C}{2}\left(\Q e^{-\ii\phi}+\left[\Q e^{-\ii\phi}\right]^{-1}\right).
\end{equation}

\paragraph{Bessel expansion.}
Use the Bessel generating function
\begin{equation}
\exp\!\left[\frac{t}{2}\left(z+z^{-1}\right)\right]=\sum_{j\in\mathbb{Z}} I_j(t)z^{j},
\end{equation}
with $t=\k\C$ and $z=\Q e^{-\ii\phi}$ to obtain
\begin{equation}
\exp\!\left[\k(A\cos\phi+B\sin\phi)\right]
=\sum_{j\in\mathbb{Z}} I_j(\k\C)\,\Q^{j}e^{-\ii j\phi}.
\end{equation}
For the primed factor,
\begin{equation}
\exp\!\left[\k(A^{*}\cos\phi'+B^{*}\sin\phi')\right]
=\sum_{j'\in\mathbb{Z}} I_{j'}(\k\C^{*})\,(\Q^{*})^{j'}e^{\ii j'\phi'}.
\end{equation}

\paragraph{Fourier series and angular integration.}
Expand
\begin{equation}
\psi(\phi)=\sum_{n\in\mathbb{Z}}c_ne^{\ii n \phi},\quad
\psi^*(\phi')=\sum_{n'\in\mathbb{Z}}c_{n'}^*e^{-\ii n' \phi'},
\end{equation}
and
\begin{equation}
e^{-\sigma\cos(\phi-\phi')}=\sum_{\ell\in\mathbb{Z}} I_{\ell}(-\sigma)\,e^{\ii \ell(\phi-\phi')}.
\end{equation}
Substituting these into Eq.~\eqref{W_double_phi_nice_app} and integrating over $\phi,\phi'$ yields Kronecker deltas that set $j=\ell+n$ and $j'=\ell+n'$.
\begin{multline}
\WF^{U}(\GA)
=|N|^{2}\WF_{0}(\GA)
\sum_{\ell\in\mathbb{Z}} I_{\ell}(-\sigma) \\
\times \sum_{n,n'\in\mathbb{Z}}
c_{n}c_{n'}^{*}\,
I_{\ell+n}(\k\C)\,I_{\ell+n'}(\k\C^{*})\,
\Q^{\ell+n}(\Q^{*})^{\ell+n'}.
\end{multline}
Define the spectral amplitudes
\begin{equation}
\mathcal{A}_{\ell}^{U}(\GA)
\equiv
\sum_{n\in\mathbb{Z}} c_{n}\,\Q^{\ell+n}\,I_{\ell+n}(\k\C),
\end{equation}
so that
\begin{equation}
\WF^{U}(\GA)
=
|N|^{2}\WF_{0}(\GA)
\sum_{\ell\in\mathbb{Z}} I_{\ell}(-\sigma)\,
\left|\mathcal{A}_{\ell}^{U}(\GA)\right|^{2}.
\label{W_modsquare_appendix_short}
\end{equation}
Using 
\begin{equation}
\left|N\mathcal{A}_{\ell}^{U}(\GA)\right|^{2}=\frac{\left|\mathcal{A}_{\ell}^{U}(\GA)\right|^{2}}{\sum_{n\in\mathbb{Z}}|c_n|^{2}I_n(\sigma)}=\mathcal{S}_{\ell}^{U}(\GA),
\end{equation}
we obtain the result stated in the main text.

\section{Branch cuts and removable singularities} 
\label{Appendix B}
The multivalued object $\C=\sqrt{Z}$ might seem problematic because crossing its principal branch cut flips $\C\mapsto -\C$ and hence $\Q=W/\C\mapsto -\Q$. However, each term in $\mathcal{A}_\ell^U$ is invariant under this flip because, for integer $p=\ell+n$,
\begin{equation}
I_p(-z)=(-1)^p I_p(z),\qquad (-\Q)^p=(-1)^p\Q^p,
\end{equation}
so $\Q^{p}I_p(\k\C)$ is unchanged when $(\C,\Q)\mapsto(-\C,-\Q)$. Therefore $\WF^U$ is single-valued (as it should be).

We now turn to the seemingly problematic $Z=\L+\ii\D=0$ case, for which we have $\C=0 $ and $\Q= W/\C$ is undefined. Clearly, one must take the limit before dividing by $\C$. From Eq.~\eqref{ZW} we have
\begin{align}
\exp \left[\k(A\cos\phi+B\sin\phi)\right]\Big|_{Z=0} 
&=\exp\!\left(\frac{\k}{2}W e^{-\ii\phi}\right), \\
&=\sum_{n=0}^{\infty}\frac{(\k W/2)^{n}}{n!}\,e^{-\ii n\phi},
\end{align}
and similarly for the $\phi'$ version by complex conjugation. If additionally $W=0$, then $A=B=0$ and the exponential equals $1$. This provides the continuous extension through $Z=0$ and is the correct way to handle the apparent singularities.


\providecommand{\noopsort}[1]{}\providecommand{\singleletter}[1]{#1}%

\end{document}